\documentclass[aps,twocolumn,nofootinbib]{revtex4}
\usepackage{color}
\usepackage{amsmath}
\usepackage{amsfonts}
\usepackage{amssymb,epsf}
\usepackage{latexsym}
\usepackage{graphicx,epsfig}
\usepackage{float}
\usepackage{subfigure}
\usepackage{epstopdf}
\usepackage[colorlinks=true,citecolor=blue,linkcolor=blue,urlcolor=black]{hyperref}
\usepackage{dcolumn}
\usepackage{psfrag}
\usepackage{wrapfig}
\usepackage{makeidx}
\usepackage{multirow}
\usepackage{tikz}
\usepackage{booktabs}
\usepackage{array}
\usepackage{supertabular}
\usepackage{booktabs}
\usepackage{longtable}
\usepackage{placeins}
\newcommand{\be}{\begin{equation}}
\newcommand{\ee}{\end{equation}}

\begin{document}
\title{Slow-roll inflation in modified cosmology inspired by generalized horizon entropy}

\author{L. Liravi$^{1}$ \footnote{leilaliravi@hafez.shirazu.ac.ir}, A. Sheykhi$^{1,2}$
\footnote{asheykhi@shirazu.ac.ir} and G. G.
Luciano$^{3}$\footnote{giuseppegaetano.luciano@udl.cat}}

\address{$^{1}$Department of Physics, College of Science, Shiraz
University, Shiraz, Iran\\ $^{2}$Biruni Observatory, College of
Science, Shiraz University, Shiraz, Iran\\
$^{3}$Department of Chemistry, Physics and Environmental and Soil
Sciences, Polytechnic School, University of Lleida, Av. Jaume II,
69, 25001 Lleida, Spain}

\begin{abstract}
We investigate a modified cosmological model based on a recently
proposed two-term generalized entropy-area relation
\cite{Luciano2026}. We first review the modified Friedmann
equations obtained from the first law of thermodynamics at the
apparent horizon and show that the same equations can be recovered
through Padmanabhan's emergent space approach. We also examine the
generalized second law of thermodynamics and find that the total
entropy of the apparent horizon and the enclosed matter is
non-decreasing under the adopted equilibrium conditions. We then
study slow-roll inflation driven by the Starobinsky potential and
obtain approximate expressions for the Hubble expansion rate and
the slow-roll parameters. For the numerical analysis, we consider
the regime in which the $\delta$-dependent contribution dominates
the modified Friedmann equation, so that the leading-order
dynamics reduce to those of a single power-like entropy model. We
calculate the inflationary observables, namely the scalar spectral
index \(n_s\) and the tensor-to-scalar ratio, \(r\), for \(N=50\),
\(55\), and \(60\). Imposing the observational constraints
\(0.961\leq n_s\leq0.969\) and \(r<0.032\), we obtain the allowed
intervals \(0.91\leq\delta\leq1.02\), \(0.90\leq\delta\leq1.10\),
and \(0.95\leq\delta\leq1.10\) for \(N=50\), \(55\), and \(60\),
respectively. Our results show that variations in $\delta$ can
significantly affect the inflationary predictions and that
specific ranges of this parameter are compatible with the adopted
observational bounds within the leading-order approximation.
\end{abstract}
 \maketitle
 \newpage
\section{Introduction\label{Intro}}
Inflationary cosmology has become one of the fundamental
components of the modern cosmological paradigm, providing a
consistent description of the early Universe. Initially proposed
to address several shortcomings of the standard Big Bang model,
inflation describes a period of rapid accelerated expansion in the
early Universe. This mechanism provides an explanation for the
observed large-scale homogeneity and isotropy of the Universe and
offers solutions to the horizon, flatness, and monopole
problems~\cite{Guth,Linde,Staro}.

In addition, quantum
fluctuations generated during the inflationary epoch are stretched
to cosmological scales, supplying the primordial density
perturbations that later evolve into the large-scale structures
observed today. In the simplest realizations, inflation is driven
by a scalar inflaton field slowly rolling along an appropriate
potential, leading to a quasi-exponential expansion characterized
by nearly constant Hubble evolution. Despite the remarkable
phenomenological success of this framework and its consistency
with current cosmological observations, the underlying physical
origin of inflation remains an open issue.

The evolution of the
Universe during inflation is governed by the Friedmann equations,
which describe the relation between the expansion rate and the
energy content of the Universe. In standard cosmology, these
equations are obtained from Einstein's field equations. However,
the dynamics of cosmic expansion can also be studied from a
thermodynamic perspective. This provides an alternative approach
to understanding the evolution of the Universe and investigating
possible modifications to the standard cosmological equations.

The idea that gravity and thermodynamics are deeply connected has
been widely explored in the literature
\cite{Jacobson:1995ab,Padmanabhan:2003gd,Padmanabhan:2009vy}. In
this framework, spacetime horizons are associated with
thermodynamic properties such as entropy and temperature. By
applying the first law of thermodynamics to the energy flux across
the apparent horizon, the Friedmann equations can be derived under
suitable assumptions \cite{Frolov:2002va,Cai:2005ra,Akbar:2006kj}.

Another important development in this direction is Verlinde's
entropic gravity proposal \cite{Ver}, which suggests that gravity
may emerge from the statistical behavior of microscopic degrees of
freedom. Based on the holographic principle and the equipartition
law of energy, this approach provides an entropic interpretation
of gravitational interactions. The possibility that gravity has an
emergent origin has motivated further investigations
\cite{Cai3,sheyECFE,Visser,SRM} (see also \cite{RevLuc} for a recent review).
Extending these ideas to
cosmology, Padmanabhan proposed that the expansion of the Universe
can be understood in terms of the emergence of cosmic space
\cite{PadEm}. In this approach, the rate of change of cosmic
volume is related to the difference between the degrees of freedom
on the horizon and those in the bulk. Under appropriate
assumptions, this relation reproduces the Friedmann equations
\cite{CaiEm,Yang,Sheyem}.

A common feature of these approaches is the important role of
entropy in the thermodynamic description of gravitational
dynamics. In particular, the relation between horizon entropy and
area plays a central role in deriving the cosmological equations.
Therefore, modifying the entropy-area relation can lead to
modified Friedmann equations and, consequently, changes in the
cosmic expansion history
\cite{CaiLM,SheT1,Odin1,SheT2,Emm2,SheB1,SheB2,Odin2,Odin3,Odin4,Odin5}.
This possibility motivates the use of generalized entropy
functions to investigate alternative cosmological scenarios
\cite{Lymperis:2018iuz, Moradpour:2016rcy,Moradpour:2017ycq,
    Moradpour:2018ivi,MohseniSadjadi:2010nu, Bamba:2018zil, Odin1,
    Nojiri:2019itp,  Hernandez-Almada:2021rjs,
    Asghari:2021bqa,  Nojiri:2021jxf,Emm2,
    Giardino:2020myz, Barrow:2020kug, Leon:2021wyx,
    Lymperis:2021qty, Ghoshal:2021ief, Jizba:2022bfz,Keskin:2021zct,Odin4, Luciano:2022ely,Dheepika:2022sio,  Luciano:2022knb,
    Nojiri:2022nmu,  Luciano:2022pzg,  Basilakos:2023kvk,
    Lambiase:2023ryq, Mohammadi:2023lss, Salehi:2023gzv,
    Jizba:2023fkp, Luciano:2023roh,  Jizba:2024klq, Petronikolou:2024zcj,
    Mondal:2024wno, Asghari:2024sbu, Karabat:2024trf}.
Such modifications may also affect the dynamics of the early
Universe, particularly during the inflationary epoch. It has also
been shown that different thermodynamic approaches based on the
same horizon entropy can lead  to distinct Friedmann equations, as
demonstrated for logarithmically corrected horizon entropy within
the generalized entropy and varying-G framework \cite{Wu2026}.

Recent studies have also revealed a close connection between
generalized statistics and certain quantum aspects of gravity,
particularly those associated with generalized uncertainty
principles. Within specific theoretical frameworks, equivalences
have been established between generalized uncertainty relations
and information-theoretic formulations based on generalized
entropies \cite{Moradpour2019,Jizba2022,Jizba2023}. These findings
provide further theoretical motivation for exploring generalized
entropy formulations in gravitational and cosmological settings.

The conventional Boltzmann-Gibbs-Shannon (BGS) entropy is
expressed as
\begin{equation}
        S_{BGS} = -\kappa \sum_{i=1}^{W} p_i \ln p_i,
\end{equation}
where \(p_i\) denotes the probability of the \(i\)-th microstate
and \(W\) represents the number of accessible microstates.
Although BGS entropy successfully describes a wide range of
physical systems, generalized entropy formulations may provide
useful alternatives for certain systems involving long-range
interactions, strong correlations, or nonstandard statistical
behavior. These considerations have motivated the development of
generalized entropy functions that extend the conventional
statistical framework.

Among the various generalized entropy formulations, a particular
model proposed recently in \cite{Luciano2026, Lucianobis}  is
based on a two-term expression associated with a generalized
scaling of the number of accessible microstates. This formulation
leads to a modified black hole entropy consisting of two
area-dependent terms. When applied within the thermodynamic
approach to gravity, the resulting entropy-area relation leads to
modified Friedmann equations and, consequently, a modified
cosmological framework with potentially distinct phenomenological
implications.

In this work, we investigate the implications of the generalized
entropy proposed in Ref. \cite{Luciano2026} for cosmological
dynamics, with particular emphasis on slow-roll inflation. We
first review the generalized entropy and the corresponding
modified Friedmann equations obtained from the first law of
thermodynamics. We then examine the emergence of cosmic space
within Padmanabhan's framework and recover the same modified
Friedmann equations. Furthermore, we investigate the validity of
the generalized second law of thermodynamics by considering the
entropy of the apparent horizon and the matter enclosed within it.
We subsequently study slow-roll inflation driven by a scalar field
with the Starobinsky potential. Starting from the modified
Friedmann equations, we derive the slow-roll parameters and
investigate the effects of the generalized entropy parameter on
the inflationary dynamics. For the observational analysis, we
consider the regime in which the contribution associated with
$\alpha_\epsilon$ is subdominant throughout the inflationary
period. We retain the leading-order contribution and examine the
dependence of the inflationary observables on $\delta$ for three
representative values of the number of e-folds, $N=50$, $55$, and
$60$.

It is worth emphasizing that the present study differs from
previous investigations of entropy-modified inflation. In
particular, one of the present author \cite{Luciano:2023roh}
investigated inflation in Barrow entropy-based cosmology using a
power-law inflaton potential and examined both slow-roll and
kinetic inflationary regimes. In contrast, the present work is
based on the recently proposed two-term generalized entropy
framework \cite{Luciano2026}. More importantly, we consider the
Starobinsky potential, $V(\phi)=V_0(1-e^{-\lambda\phi})^2$, rather
than the power-law potential adopted in Ref.
\cite{Luciano:2023roh}. Unlike power-law potentials, the
Starobinsky potential approaches a nearly flat plateau at large
field values, leading to different inflationary dynamics and
predictions for the scalar spectral index and the tensor-to-scalar
ratio. Our analysis therefore examines the observational
implications of generalized entropy corrections in a different
inflationary setting. The present work also differs from the study
by Keskin and Kurt \cite{Keskin:2023kk} on Tsallis inflationary
model. First, the authors of \cite{Keskin:2023kk} impose the
constant-roll condition $\ddot\phi=\gamma H\dot\phi$ and consider
chaotic power-law potentials $V(\phi)=V_0\phi^n$ with $n$ treated
as a free parameter, whereas we work in the standard slow-roll
regime with the Starobinsky potential, so that the inflationary
dynamics and the resulting $n_s$-$r$ predictions are qualitatively
different. Second, the role of the entropy parameter is different.
In \cite{Keskin:2023kk}, the Tsallis parameter $\beta$ is
determined graphically for fixed $\gamma=0.018$ and $N=60$, and
negative $\beta$ values are interpreted as a quintessence-like
dark energy component in the early universe, while in our work the
generalized entropy parameter $\delta$ is constrained directly by
confronting the leading-order predictions with the Planck/BICEP
bounds. Finally, our paper also includes a thermodynamic
consistency analysis including recovery of the modified Friedmann
equations via Padmanabhan's emergent space approach and
verification of the generalized second law of thermodynamics.

The paper is organized as follows. In Section II, we review the
new generalized entropy and its corresponding entropy-area
relation. In Section III, we review the derivation of the modified
Friedmann equations from the first law of thermodynamics applied
to the apparent horizon of the Universe. In Section IV, we
investigate the emergence of cosmic space within Padmanabhan's
framework and show that this approach reproduces the modified
Friedmann equations discussed in Section III. In Section V, we
examine the validity of the generalized second law of
thermodynamics. In Section VI, we study slow-roll inflation driven
by the Starobinsky potential within the modified cosmological
framework. We derive the slow-roll parameters, calculate the
scalar spectral index and the tensor-to-scalar ratio, and compare
the predictions with observational constraints to determine the
allowed ranges of the generalized entropy parameter. Finally, in
Section VII, we summarize our main results and discuss possible
future directions. Throughout this work, we adopt natural units in
which \(\hbar=c=k_B=1\) and hence $G=\ell_p^2$.
\section{A NEW GENERALIZED ENTROPY \label{Intro2}}
In this section, we review the physical motivation behind the
generalized entropy considered in Ref. \cite{Luciano2026}. Under
standard BGS statistics, entropy follows a holographic area law,
\cite{tHooft:1993dmi,Susskind:1994vu}
\begin{equation}
    \label{arealaw}
S_{BGS}\,\propto\,\log W\,\propto\, L^2\,,
\end{equation}
with $L$ denoting the system's characteristic size. Consequently,
the number of available microstates scales as $W = g(L)\xi^{L^2}$
(where $\xi > 1$). Here, $g(L)$ is a function that weakly depends
on $L$, meaning that for sufficiently large systems, $\log(g(L))$
becomes negligible compared to any positive power of $L$. This
scaling behavior does not allow the BGS entropy to be considered a
fully thermodynamic entropy, in the sense of being extensive. This
naturally leads to a specific modification, namely the
$\delta$-entropy, which takes the form of a power law of the area,
expressed as  \cite{Tsallis:2013,Tsallis:2019giw}
 \begin{equation}
        \label{deltatsallis}
        S_\delta = \Gamma_\delta (L^2)^\delta.
\end{equation}
Here, $\Gamma_\delta$ is a constant that depends on $\delta$. For
the special case $\delta=1$, this expression recovers the standard
Bekenstein-Hawking result $\Gamma_\delta = (4\ell_p^2)^{-1}$ (with
$k_B=1$), where $\ell_p$ denotes the Planck length.

At this juncture, it is worth pointing out that an analogous
power-law generalization of the Bekenstein-Hawking entropy was
introduced by Barrow \cite{Barrow:2020tzx}, motivated by a
deformed holographic scaling originating at the
quantum-gravitational level. The physical rationale behind this
proposal lies in the anticipated fractal geometry of a black hole
horizon, induced by quantum fluctuations
\cite{Jalalzadeh:2021gtq,Jalalzadeh:2022uhl, Buoninfante:2020guu}.
The associated entropy is given by
  \begin{equation}\label{DeltaB}
    S_\Delta=\Gamma_\Delta \left(L^2\right)^{1+\frac{\Delta}{2}},
\end{equation}
where $\Delta$ represents the anomalous dimension,
  quantifying the deviation of the scaling dimension
  $2+\Delta$ from its classical value $2$.
  From Eq.~\eqref{DeltaB}, the corresponding modified
  scaling of the number of accessible microstates can
  be expressed as \cite{Jizba:2024klq}
  \begin{equation}
    W_\Delta = g(L)\,\xi^{L^{2+\Delta}},
    \qquad \xi>1.
  \end{equation}
  In the original Barrow model, the deformation parameter
  is restricted to $0\leq\Delta\leq1$, where $\Delta=0$
  corresponds to the standard smooth horizon geometry,
  while $\Delta=1$ represents the maximal deformation
  associated with a fractal-like horizon structure.
  However, renormalization-group analyses in quantum
  field theory indicate that negative anomalous
  dimensions can also arise in certain systems
  \cite{Dagotto:1989gp}. This motivates considering
  an extended parameter range $-1<\Delta\leq1$,
  although such an extension goes beyond the original
  geometrical assumptions of the Barrow model.
  \\ Motivated by the single-parameter generalizations
  discussed above, such as the Tsallis and Barrow
  entropies, Luciano and Saridakis \cite{Luciano2026}
  proposed a more general entropy framework involving
  two independent parameters. The corresponding
  generalized entropy is defined as \cite{Luciano2026}
  \begin{eqnarray}
    \nonumber
    S_{\delta,\epsilon}&=&\eta_\delta \sum_i  p_i \left(\log
    \frac{1}{p_i}\right)^\delta\,+\,\eta_\epsilon \sum_i p_i \left(\log
    \frac{1}{p_i}\right)^\epsilon\\[2mm]
    &=&\eta_\delta\left(\log W\right)^\delta\,+\,\eta_\epsilon\left(\log
    W\right)^\epsilon\,,
    \label{genentropyexpr}
  \end{eqnarray}
  \\ where $\delta,\epsilon>0$, and the second equality
  holds for equiprobable microstates, $p_i=1/W$.
  A related motivation for a two-term entropy-area
  relation can be obtained by considering the following
  generalized scaling of the number of accessible
  microstates
  \begin{equation}
    \label{microscaling}
    W_{\delta,\epsilon} = g(L)\, \xi^{L^{2\delta}}\, \tilde{\xi}^{L^{2\epsilon}}, \quad \xi, \tilde{\xi} > 1.
  \end{equation}
  Indeed, by substituting $W_{\delta,\epsilon}$ into Eq. \eqref{arealaw}, one recovers the following modified entropy-area law in the macroscopic
  limit \cite{Luciano2026}
  \begin{equation}
    \label{Sde}
    S_{\delta,\epsilon} = \gamma_\delta \left(L^2\right)^\delta + \gamma_\epsilon \left(L^2\right)^\epsilon = \gamma_\delta A^\delta + \gamma_\epsilon A^\epsilon,
  \end{equation}
 \\ where $A = L^2$ represents the boundary surface area,
 and $\gamma_\delta$ and $\gamma_\epsilon$ are appropriate
 positive constants with dimensions of $[L^{-2\delta}]$
 and $[L^{-2\epsilon}]$, respectively.

 It is easy to check that the Bekenstein--Hawking formula
 is recovered in three special cases:
 (1) $\delta = 1$, with
 $\gamma_\delta = 1/(4\ell_p^2)$ and $\gamma_\epsilon = 0$;
 (2) $\epsilon = 1$, with
 $\gamma_\delta = 0$ and $\gamma_\epsilon = 1/(4\ell_p^2)$;
 and (3) $\delta = \epsilon = 1$, where
 $\gamma_\delta = \gamma_\epsilon = 1/(8\ell_p^2)$.
 \\Additionally, when $\delta = \epsilon$, the generalized
 entropy $S_{\delta,\epsilon}$ reduces to the
 $\delta$-Tsallis and Barrow entropies as particular cases. In particular, setting $\gamma_\epsilon = 0$ yields
 the Tsallis entropy form,
 $S_\delta = \gamma_\delta A^\delta$,
 which represents a special case of the generalized
 two-parameter framework.The generalized entropy-area relation in Eq. \eqref{Sde} will serve as the basis for our subsequent cosmological analysis.
\section{Modified Friedmann equations from the first law of thermodynamics\label{MFE}}
In this section, we review the modified Friedmann equations
obtained by applying the first law of thermodynamics to the
apparent horizon of the Universe, using the generalized
entropy-area relation introduced in the previous section. This
approach provides a thermodynamic description of cosmic expansion
and shows how modifications to horizon entropy affect the
Friedmann equations. Thermodynamics of the apparent horizon has
also been investigated in the context of quadratic gravity,
including the generalized Misner--Sharp energy and Wald entropy
\cite{Ilkhchi2026}.

We consider a spatially homogeneous and isotropic universe
described by the line element \be \label{FRW} ds^2 = h_{bc}\,dx^b
dx^c + \tilde{r}^2 \left(d\theta^2 + \sin^2\theta \,
d\phi^2\right), \ee where $\tilde{r} = a(t)r$, $x^0 = t$, $x^1 =
r$, and the two-dimensional metric is given by $h_{bc} =
\mathrm{diag}(-1, a^2/(1 - kr^2))$, with $k = -1, 0, 1$
corresponding to open, flat, and closed universes, respectively.
The dynamical apparent horizon, defined as a marginally trapped
surface with vanishing expansion, is determined by the condition
$h^{\mu\nu}\partial_\mu \tilde{r} \,\partial_\nu \tilde{r} = 0$,
which indicates that the vector $\nabla \tilde{r}$ is null on the
apparent horizon surface. For an FRW geometry, the apparent
horizon radius, denoted by $\tilde{r}_A$, evolves explicitly as
\cite{Hay1,Hay2,Bak}
\begin{equation}\label{ra}
    \tilde{r}_A = \frac{1}{\sqrt{H^2 + k/a^2}}.
\end{equation}
with $H = \dot{a}/a$ representing the Hubble parameter. In the
subsequent analysis, we adopt the flat universe assumption
($k=0$), which is justified by the latest CMB and BAO observations
\cite{Planck:2018vyg}. Accordingly, the apparent horizon radius in
\eqref{ra} takes the simplified form $\tilde{r}_A = 1/H$.

In order to apply the first law of thermodynamics, we need to
associate an entropy and a temperature with the Universe's
horizon. These are obtained from black hole thermodynamics by
replacing the black hole horizon with the apparent horizon. The
temperature is determined from the surface gravity $\kappa =
\frac{1}{2\sqrt{-h}}\partial_a\left(\sqrt{-h}\,h^{ab}\partial_b\tilde{r}\right)$,
which yields \cite{Akbar:2006kj}
    \begin{equation} \label{dama}
        T_h = \frac{\kappa}{2\pi} = -\frac{1}{2\pi\tilde{r}_A} \left(1 - \frac{\dot{\tilde{r}}_A}{2H\tilde{r}_A}\right).
    \end{equation}
For $\dot{\tilde r}_A<2H\tilde r_A$, the surface gravity of the
apparent horizon is negative. To ensure a non-negative physical
temperature, we define the apparent horizon temperature as
$T_h=|\kappa|/(2\pi)$. With this convention, whenever $\kappa<0$,
the thermodynamic identity must be consistently written as
$dE=-T_h\,dS_h+W\,dV$, where the minus sign accounts for the
negative surface gravity. In the quasi-static limit, characterized
by $|\dot{\tilde r}_A|\ll 2H\tilde r_A$, the apparent horizon
evolves slowly compared with the Hubble timescale, and its
temperature reduces to $T_h\simeq 1/(2\pi\tilde r_A)$.

At this
stage, we should emphasize that we will work under the equilibrium
hypothesis, which assumes that the horizon temperature matches
that of the fluid filling the Universe.   We assume the Universe
is filled with a perfect fluid described by $T_{\mu\nu} = (\rho +
p)u_\mu u_\nu + p g_{\mu\nu}$, where $\rho$ and $p$ are the
density and pressure. Since no energy crosses the horizon, the
energy-momentum is conserved, $\nabla_\mu T^{\mu\nu} = 0$, leading
to
    \begin{equation}    \label{cont}
        \dot{\rho} + 3H(\rho + p) = 0.
    \end{equation}
    The change in cosmic volume also introduces a work density \cite{Hay2}
    \begin{equation}
        \label{work}
        W = -\frac{1}{2} T^{\mu\nu} h_{\mu\nu} = \frac{1}{2}(\rho - p).
    \end{equation}
    Finally, we apply the first law of thermodynamics at the apparent horizon \cite{Cai:2005ra}
\begin{equation}
    \label{fltherm}
    -\delta Q\,=\,dE\,=\,T_h dS\,+\, W dV\,,
\end{equation}
With the total energy defined as $E = \rho V$, where $V = \frac{4}{3}\pi \tilde{r}_A^3$, differentiation yields $dE = 4\pi \tilde{r}_A^2 \rho d\tilde{r}_A + \frac{4\pi}{3}\tilde{r}_A^3 \dot{\rho} dt$. By invoking the conservation equation \eqref{cont}, this reduces to
\begin{equation} \label{de}
    dE = 4\pi \tilde{r}_A^2 \rho d\tilde{r}_A - 4\pi H \tilde{r}_A^3 (\rho + p) dt.
\end{equation}
Using the generalized entropy relation \eqref{Sde}, its differential takes the form
\begin{equation} \label{ds}
    dS_{\delta,\epsilon}\,=\,  2\left[\left(4\pi\right)^\delta
    \gamma_\delta\hspace{0.2mm} \delta\hspace{0.2mm}\tilde r_A^{2\delta-1} \,+\,
    \left(4\pi\right)^\epsilon \gamma_\epsilon\hspace{0.2mm}
    \epsilon\hspace{0.2mm}\tilde r_A^{2\epsilon-1}
    \right]d\tilde r_A\,.
\end{equation}
Inserting Eqs. \eqref{work},  \eqref{de}, and  \eqref{ds} into the first law  \eqref{fltherm}, and using the temperature definition  \eqref{dama} , we obtain
\begin{equation}\label{Fried1}
    \begin{aligned}
        4\pi H \tilde r_A^{3}(\rho+p)\,dt
        &=
    \frac{1}{\pi \tilde r_A}    (4\pi)^\delta \gamma_\delta\,\delta\,
        \tilde r_A^{2\delta-1}\,d\tilde r_A
        \\
        &\quad
    +   \frac{1}{\pi \tilde r_A}    (4\pi)^\epsilon \gamma_\epsilon\,\epsilon\,
        \tilde r_A^{2\epsilon-1}\,d\tilde r_A .
    \end{aligned}
\end{equation}
Using Eq. \eqref{cont} and after some simplifications, we obtain
\begin{equation} \label{Fried2}
-\frac{\left(4\pi\right)^\delta\gamma_\delta\hspace{0.2mm} \delta\hspace{0.2mm} }{\pi} \tilde r_A^{2\delta-5}d\tilde r_A-\frac{\left(4\pi\right)^\epsilon\gamma_\epsilon\hspace{0.2mm} \epsilon\hspace{0.2mm}}{\pi}\tilde r_A^{2\epsilon-5}d\tilde r_A=\frac{4\pi}{3} d\rho.
\end{equation}
By integrating both sides, we obtain the following result
\begin{equation}
    \label{FeqSde}
    \frac{G}{\pi}\left[\frac{\left(4\pi\right)^\delta\gamma_\delta\hspace{0.2mm}
 \delta\hspace{0.2mm}\tilde r_A^{2\delta-4}}{2-\delta}+\frac{\left(4\pi\right)^\epsilon\gamma_\epsilon\hspace{0.2mm}
 \epsilon\hspace{0.2mm}\tilde r_A^{2\epsilon-4}}{2-\epsilon}\right]\,=\,\frac{8\pi G}{3}\rho\,+\,C\,.
\end{equation}
where \(C\) is an integration constant with dimensions
\([L^{-2}]\), which we set to zero in what follows. Besides, we
have multiply both sides by factor $G$. Using relation \eqref{ra}
for a flat universe ($k=0$), this expression can be rewritten as
    \begin{equation}
    \label{eq:main}
    \alpha_\delta H^{4-2\delta} + \alpha_\epsilon H^{4-2\epsilon} = \frac{8\pi
    G}{3}\,\rho,
\end{equation}
where we have defined
\begin{equation}
    \alpha_{\delta} \equiv \frac{(4\pi)^\delta G\,\gamma_\delta\,\delta}{(2-\delta)\pi},
\end{equation}
and $\alpha_{\epsilon}$ is defined analogously by replacing
$\delta$ with $\epsilon$.

It is worth noting that the derivative of the generalized horizon
entropy with respect to the apparent horizon radius can be
    expressed as
    \begin{equation}
        \frac{dS}{d\tilde{r}_A}
        =8\pi\tilde{r}_A S'(A),
    \end{equation}
    where $A=4\pi\tilde{r}_A^2$ and $S'(A)\equiv dS/dA$. Accordingly,
    Eq.~(\ref{Fried1}) can be rewritten as
    \begin{equation} \label{Hsp}
        4\pi H\tilde{r}_A^3(\rho+p)
        =4S'(A)\dot{\tilde{r}}_A.
    \end{equation}
    In a spatially flat universe, we have
    $\tilde{r}_A=1/H$ and hence
    $\dot{\tilde{r}}_A=-\dot{H}/H^2$.
    Substituting these relations into Eq. (\ref{Hsp}),
    yields
    \begin{equation}
        \dot{H}=-\frac{\pi}{S'(A)}(\rho+p).
    \end{equation}
    This equation can be expressed in the standard form
    \begin{equation}
        \dot{H}=-4\pi G_{\mathrm{eff}}(A)(\rho+p),
    \end{equation}
    provided the effective gravitational coupling is
    defined as
    \begin{equation}
        G_{\mathrm{eff}}(A)
        =\frac{1}{4S'(A)}
        =\frac{1}{4\left(
            \delta\gamma_\delta A^{\delta-1}
            +\epsilon\gamma_\epsilon A^{\epsilon-1}
            \right)}.
    \end{equation}
    In the limiting case where $S=A/4G$, we have $ G_{\mathrm{eff}}=G$. This effective gravitational coupling coincides
    with that derived in Ref.~\cite{Lu2025} within
    Jacobson's thermodynamic approach.
    This correspondence
    holds at the level of the differential cosmological
    equation and does not necessarily imply the equivalence
    of the underlying gravitational field equations.
    More generally, a prescribed horizon entropy does
    not necessarily determine the underlying gravitational
    theory or spacetime geometry uniquely \cite{Ong2026}.

\section{Emergence of the cosmic space}
The idea that gravity may be an emergent phenomenon provides an
alternative perspective on the origin of cosmic expansion. In this
context, Padmanabhan proposed that cosmic space is not merely a
pre-existing geometric background, but can emerge progressively as
cosmic time evolves. According to this viewpoint, the expansion of
the Universe is driven by the difference between the number of
degrees of freedom associated with the horizon, \(N_{\rm sur}\),
and those contained in the bulk, \(N_{\rm bulk}\). In a pure de
Sitter universe, these degrees of freedom are in balance, \(N_{\rm
sur}=N_{\rm bulk}\), corresponding to a state of holographic
equipartition. A departure from this equilibrium provides the
driving mechanism for the emergence of cosmic space, with the rate
of change of the cosmic volume determined by the difference
\(N_{\rm sur}-N_{\rm bulk}\)~\cite{PadEm}. Within this framework,
the surface degrees of freedom are associated with the entropy of
the cosmic horizon, while the bulk degrees of freedom are
determined through the equipartition law of energy and the Komar
energy of the matter enclosed by the horizon. Consequently,
modifications to the horizon entropy can alter the number of
surface degrees of freedom and, in turn, the cosmological
expansion dynamics. This approach has been applied to various
entropy-corrected cosmological models, including those inspired by
MOND theory, zero-point length corrections, and (dual) Kaniadakis
entropy~\cite{Sheykhi2025MOND,Sheykhi2025Nonsingular,Sheykhi2025BBN}.
Motivated by these developments, we apply Padmanabhan's emergent
space paradigm to the generalized entropy-area relation introduced
in Eq.~\eqref{Sde}, with the aim of recovering the modified
Friedmann equation obtained in the preceding section. Accordingly,
Padmanabhan proposed that the emergence of cosmic space is
governed by the following expansion law~\cite{PadEm}
\begin{equation}
    \frac{dV}{dt} \propto (N_{\text{sur}} - N_{\text{bulk}}).
\end{equation}
For a flat universe, he adopted the temperature and volume as $T =
H/2\pi$ and $V = 4\pi/3H^3$, respectively, based on the
asymptotically de Sitter nature of the Universe. He further
assumed that the expansion law is governed by the difference in
degrees of freedom, leading to the relation
\begin{equation}\label{v}
    \frac{dV}{dt} = G(N_{\text{sur}} - N_{\text{bulk}}).
\end{equation}
For a nonflat universe, this relation must be generalized, as proposed in  \cite{Sheyem}, yielding the modified expansion law
\begin{equation}\label{pa}
    \frac{dV}{dt} = G \,\tilde{r}_A H(N_{\text{sur}} -
    N_{\text{bulk}}).
\end{equation}
Hence, in a nonflat universe, the volume increase is still driven
by $(N_{\text{sur}} - N_{\text{bulk}})$, but the proportionality
constant is replaced by the ratio $\tilde{r}_A H$. In the flat
case, where $\tilde{r}_A = H^{-1}$, this reduces to the original
proposal \eqref{v}.\\Now we start by defining the effective area
of the holographic surface associated with the entropy
\eqref{Sde}, namely
\begin{align}
    \widetilde{A} &= 4G\gamma_\delta A^\delta + 4G\gamma_\epsilon A^\epsilon \notag \\
    &= 4G \gamma_\delta \left(4 \pi \tilde{r}_A^2\right)^\delta + 4G \gamma_\epsilon \left(4 \pi \tilde{r}_A^2\right)^\epsilon
\end{align}

With this definition in hand, we now turn to the derivation of the modified Friedmann equation. Next, we compute the corresponding increase in the effective volume
\begin{align}
    \frac{d\widetilde{V}}{dt} = \frac{\tilde{r}_A}{2} \frac{d\widetilde{A}}{dt}
    &= 4G\gamma_\delta \delta (4\pi)^\delta \tilde{r}_A^{2\delta} \dot{\tilde{r}}_A \notag \\
    &\quad +4G \gamma_\epsilon \epsilon (4\pi)^\epsilon \tilde{r}_A^{2\epsilon} \dot{\tilde{r}}_A.
\end{align}
This expression can be rewritten in the following form
\begin{align}\label{vv}
    \frac{d\widetilde{V}}{dt} &= 4G\gamma_\delta \delta (4 \pi)^\delta \frac{\tilde{r}_A^5}{(2\delta - 4)} \frac{d}{dt} \left( \tilde{r}_A^{2\delta - 4} \right) \notag \\
    &\quad + 4G\gamma_\epsilon \epsilon (4 \pi)^\epsilon \frac{\tilde{r}_A^5}{(2\epsilon - 4)} \frac{d}{dt} \left( \tilde{r}_A^{2\epsilon - 4}
    \right).
\end{align}
The temperature assigned to the apparent horizon is taken to be
\begin{equation}
    T=\frac{1}{2\pi \tilde{r}_A}.
\end{equation}
Based on Eq. \eqref{vv}, we propose the following expression for the number of degrees of freedom on the apparent horizon with modified entropy
\begin{equation}\label{nsur}
 N_{\mathrm{sur}} = \frac{4 \gamma_\delta \delta}{2 - \delta}
  \left(4 \pi \tilde{r}_A^2\right)^\delta + \frac{4 \gamma_\epsilon \epsilon}{2 - \epsilon} \left(4 \pi \tilde{r}_A^2\right)^\epsilon.
\end{equation}
The Komar energy inside a sphere of volume $V = \frac{4\pi}{3}\tilde{r}_A^3$ is given by
\begin{equation}
    E_{\text{Komar}} = |\rho + 3p| V.
\end{equation}
The equipartition theorem then gives the bulk degrees of freedom as
\begin{equation}
    N_{\text{bulk}} = \frac{2|E_{\text{Komar}}|}{T}.
\end{equation}
Since we require $N_{\text{bulk}} > 0$, we adopt $\rho + 3p < 0$ , which yields
\begin{equation}\label{nbulk}
    N_{\text{bulk}} = -\frac{16\pi^2}{3} \tilde{r}_A^4 (\rho + 3p).
\end{equation}
By replacing V with the effective volume  $\widetilde{V}$ in the proposal \eqref{pa}, and then substituting Eqs. \eqref{nsur} and \eqref{nbulk} into it, we obtain
\begin{equation}
    \begin{aligned}
        & c_1 (2-\delta)  \tilde{r}_A^{2\delta} \dot{\tilde{r}}_A + c_2 (2-\epsilon)  \tilde{r}_A^{2\epsilon} \dot{\tilde{r}}_A \\
        & = \tilde{r}_A H \left[ c_1 \tilde{r}_A^{2\delta} + c_2 \tilde{r}_A^{2\epsilon}+\frac{16 \pi^2 G}{3} (\rho+3p) \tilde{r}_A^4 \right].
    \end{aligned}
\end{equation}
where the constants $c_1$ and $c_2$ are defined as
\begin{equation}
    c_1 \equiv \frac{4G\gamma_\delta \delta (4\pi)^\delta}{2-\delta}, \qquad
    c_2 \equiv \frac{4G\gamma_\epsilon \epsilon (4\pi)^\epsilon}{2-\epsilon}.
\end{equation}
Now, by dividing both sides of the equation by $4\pi H \tilde{r}_A^5$, the following expression is obtained
\begin{equation}
    \begin{aligned} \label{c}
        &\frac{c_1}{4\pi}(2-\delta)\frac{\tilde r_A^{2\delta-5}}{H}\dot{\tilde r}_A
        -\frac{c_1}{4\pi}\tilde r_A^{2\delta-4}
        +\frac{c_2}{4\pi}(2-\epsilon)\frac{\tilde r_A^{2\epsilon-5}}{H}\dot{\tilde r}_A
        \\
        &\qquad
        -\frac{c_2}{4\pi}\tilde r_A^{2\epsilon-4}=
        \frac{4\pi G}{3}(\rho+3p).
    \end{aligned}
\end{equation}
where $\frac{c_1}{4\pi}
= \frac{(4\pi)^\delta G\,\gamma_\delta\,\delta}{(2-\delta)\pi}= \alpha_{\delta}
$ and  $\frac{c_2}{4\pi}
= \frac{(4\pi)^\epsilon G\,\gamma_\epsilon\,\epsilon}{(2-\epsilon)\pi}= \alpha_{\epsilon}
$. Next, we multiply both sides of Eq.\eqref{c} by the factor $-2\dot{a}a$. Then, making use of the continuity equation \eqref{cont}, we reach
\begin{equation}
\alpha_{\delta} \frac{d}{dt}\left( a^2 \tilde{r}_A^{2\delta-4}\right)+\alpha_{\epsilon} \frac{d}{dt}\left( a^2 \tilde{r}_A^{2\epsilon-4}\right) =\frac{8 \pi
        G}{3} \frac{d}{dt}(\rho a^2). \label{Frgb2}
\end{equation}
Integrating both sides of Eq.~\eqref{Frgb2} and using
Eq.~\eqref{ra}, the modified Friedmann equation is obtained. For a
spatially flat universe ($k=0$) and a vanishing integration
constant, the resulting equation reduces to Eq.~\eqref{eq:main},
in agreement with the result obtained from the first law of
thermodynamics. This agreement demonstrates the consistency of the
two approaches within the assumptions adopted in this work.
\section{Generalized second law of thermodynamics}
An important aspect of cosmological models based on modified
entropy is their consistency with the generalized second law of
thermodynamics. This law requires that the total entropy of the
apparent horizon and the matter enclosed within it should not
decrease during cosmic evolution. The validity of this condition
in an accelerating universe has been examined in several previous
studies \cite{wang2,wang3,SheyGSL}.

To investigate the validity of the generalized second law within
the present framework, we consider the entropy associated with the
apparent horizon, as defined in Eq. \eqref{Sde}. Combining Eq.
\eqref{Fried2} with the continuity equation \eqref{cont}, we
obtain
\begin{equation}
\left[\frac{(4\pi)^\delta\gamma_\delta \delta}{\pi}   \tilde r_A^{2\delta-5} + \frac{(4\pi)^\epsilon\gamma_\epsilon \epsilon}{\pi} \tilde r_A^{2\epsilon-5} \right] \dot{\tilde r}_A = 4\pi  H(\rho+p)
\end{equation}
Solving for $\dot{\tilde {r}}_{A}$ we get
\begin{equation}
\dot{\tilde r}_A = \frac{4\pi^2 H(\rho+p)}{(4\pi)^\delta\gamma_\delta \delta \tilde r_A^{2\delta-5} + (4\pi)^\epsilon\gamma_\epsilon \epsilon \tilde r_A^{2\epsilon-5}} \label{rdot}
\end{equation}
With $\delta, \epsilon > 0$, the sign of $\dot{\tilde{r}}_A$ is fixed by that of $\rho + p$. For $\rho + p > 0$ (the dominant energy condition), we obtain $\dot{\tilde{r}}_A > 0$. We now evaluate $T_h \dot{S}_h$.
\begin{equation}\label{TSh1}
    T_h \dot{S}_h =
    \left(1-\frac{\dot{\tilde r}_A}{2H\tilde r_A}\right)
    \left[
    \frac{\delta\gamma_\delta(4\pi)^\delta \tilde r_A^{2\delta-2}}{\pi}
    +
    \frac{\epsilon\gamma_\epsilon(4\pi)^\epsilon \tilde r_A^{2\epsilon-2}}{\pi}
    \right]
    \dot{\tilde r}_A .
\end{equation}
After some simplification and using Eq. (\ref{rdot}), the following result is obtained
\begin{equation}\label{TSh2}
    T_{h} \dot{S_{h}} =4\pi H {\tilde{r}_{A}^3}
    (\rho+p)\left(1-\frac{\dot {\tilde r}_A}{2H\tilde r_A}\right).
\end{equation}
The current accelerated expansion of our Universe allows its equation of state to cross the phantom boundary, $w_D = p/\rho < -1$. In this regime, the dominant energy condition can be violated ($\rho + p < 0$), which means the usual second law $\dot{S}_h \geq 0$ may not be valid. Thus, we must examine the generalized second law, requiring $\dot{S}_h + \dot{S}_m \geq 0$. We proceed by using the Gibbs equation \cite{Pavon2}.
\begin{equation}\label{Gib2}
    T_m dS_{m}=d(\rho V)+pdV=V d\rho+(\rho+p)dV,
\end{equation}
where $T_m$ and $S_m$ represent the temperature and entropy of the matter inside the apparent horizon. We invoke the local equilibrium hypothesis, which requires the temperature of the system to be uniform and equal to the horizon temperature, $T_m = T_h$ \cite{Pavon2}. It is worth emphasizing that a large difference between these temperatures would trigger heat exchange, thereby violating the equilibrium condition. Therefore, from the Gibbs equation (\ref{Gib2}), we can derive
\begin{equation}\label{TSm2}
    T_{h} \dot{S_{m}} =4\pi {\tilde{r}_{A}^2}\dot {\tilde
        r}_A(\rho+p)-4\pi {\tilde{r}_{A}^3}H(\rho+p).
\end{equation}
To verify the generalized second law, we consider the evolution of $S_h + S_m$. Adding Eqs. (\ref{TSh2}) and (\ref{TSm2}) gives
\begin{equation}\label{GSL2}
    T_h (\dot{S}_h + \dot{S}_m) = 2\pi \tilde r_A^2 (\rho+p) \dot{\tilde
    r}_A.
\end{equation}
 By inserting $\dot {\tilde
    r}_A$ from Eq. (\ref{rdot}) into (\ref{GSL2}) we reach
\begin{equation}\label{GSL3}
 T_h (\dot{S}_h + \dot{S}_m) = \frac{8\pi^3 \tilde r_A^2 H (\rho+p)^2}{(4\pi)^\delta\gamma_\delta \delta \tilde r_A^{2\delta-5} + (4\pi)^\epsilon\gamma_\epsilon \epsilon \tilde r_A^{2\epsilon-5}} \ge
        0.
\end{equation}
With $\delta, \epsilon > 0$, the right-hand side is always
non-negative, yielding $\dot{S}_h + \dot{S}_m \geq 0$. Thus, in a
generalized entropy framework, the total entropy is a
non-decreasing function of time, ensuring the validity of the
generalized second law. Having established the thermodynamic
consistency of the modified Friedmann equations, we now turn to
their cosmological implications in the early Universe,
particularly during the inflationary epoch.
\section{Inflationary dynamics in the generalized entropy framework}
In this section, we investigate
inflation within the framework of Friedmann cosmology modified by the generalized
entropy proposal. Since inflation is an early-time accelerated expansion phase, it
provides a natural arena to test the phenomenological viability of the proposed
cosmological equations.

Following the analyses presented in
Refs.~\cite{Keskin:2021zct,Luciano:2023roh}, we focus on the
high-energy regime of the early Universe and employ the slow-roll
approximation~\cite{OdSR}. We assume that the cosmic dynamics are
driven by a minimally coupled scalar field \( \phi \) with a
self-interacting potential \( V(\phi) \).

In this framework, the inflationary dynamics can be characterized
by two key observational quantities: the tensor-to-scalar ratio
\(r\) and the scalar spectral index \(n_s\) of the primordial
curvature perturbations. In the standard framework
of single-field slow-roll inflation with a canonical scalar field
minimally coupled to Einstein gravity, these quantities are given,
to leading order in the slow-roll approximation,
by~\cite{Inf1,Inf2}
\begin{eqnarray}
    \label{r}
    r&=&16\epsilon_{\rm sr}\,,\\[2mm]
    n_s&=& 1-4\epsilon_{\rm sr}+2\eta_{\rm sr}\,,
    \label{ns}
\end{eqnarray}
where the exact Hubble slow-roll parameters are defined as
\begin{eqnarray}
    \label{slow1}
    \epsilon _{\rm sr} &=& - \frac{\dot H}{H^2}\,,\\[2mm]
    \eta_{\rm sr}&=&-\frac{\ddot H}{2H\dot H}\,.
    \label{slow2}
\end{eqnarray}
It is worth emphasizing that Eqs.~(\ref{r}) and (\ref{ns})
are conventionally derived within the framework of general
relativity. In the present approach, the generalized entropy
modifies the cosmological dynamics through the thermodynamic
description of the apparent horizon, yielding modified Friedmann
equations at the background level. Since these equations alone
do not uniquely determine the dynamics of scalar and tensor
perturbations, we employ the standard slow-roll expressions as
a phenomenological prescription that allows us to isolate and
quantify the impact of entropy-induced modifications to the
background evolution on the inflationary observables. The
resulting predictions and observational constraints should
therefore be understood within this framework. A consistent
extension of the generalized entropy approach to the perturbative
level, which would enable us to assess possible additional
corrections to the primordial power spectra, represents a
natural continuation of the present analysis.

In the standard framework of canonical scalar field theory, the
inflationary dynamics are governed by the Lagrangian $\mathcal L =
X - V(\phi),$ where $ X = -\frac{1}{2} g^{\mu\nu} \partial_\mu
\phi \, \partial_\nu \phi $ represents the kinetic term, and
\(V(\phi)\) denotes the self-interacting potential. Assuming a
spatially homogeneous background, the corresponding energy density
and pressure take the familiar forms
\begin{equation} \label{pp}
    \rho_\phi = \frac{\dot{\phi}^2}{2} + V(\phi), \qquad
    p_\phi = \frac{\dot{\phi}^2}{2} - V(\phi).
\end{equation}
The energy density and pressure defined above satisfy the
continuity equation \eqref{cont}, which can be rewritten as the
standard Klein-Gordon equation governing the evolution of the
scalar field
\begin{equation}
    \label{KG}
    \ddot{\phi} + 3H \dot{\phi} + V_{,\phi} = 0,
\end{equation}
where \( V_{,\phi} \equiv dV/d\phi \). In the slow-roll regime,
the scalar field rolls down its potential at a rate much slower
than the Hubble expansion. As a result, the kinetic energy is
subdominant compared to the potential energy, and the second-order
time derivative in the equation of motion can be safely neglected.
The slow-roll conditions are therefore expressed as
~\cite{Inf1,duality}
\begin{equation}\label{SRC}
    |\ddot{\phi}|\ll 3H|\dot{\phi}|,
    \qquad
    \frac{\dot{\phi}^{\,2}}{2}\ll V(\phi).
\end{equation}
Under these assumptions, the modified Friedmann equations simplify
considerably, allowing us to establish a direct connection between
the inflationary observables and the parameters of the generalized
entropy framework. A detailed analysis of this connection will be
carried out in the following sections for specific potential
models.
To solve the modified Friedmann equation~(\ref{eq:main}), we
assume that the term proportional to $\alpha_{\delta}$ gives the
dominant contribution, whereas the term proportional to
$\alpha_{\epsilon}$ can be treated as a small perturbation. This
assumption is valid provided that
\begin{equation}\label{tagh}
    \left|\frac{\alpha_{\epsilon}}{\alpha_{\delta}}\right| H^{2\delta-2\epsilon} \ll 1.
\end{equation}
For an inflationary background characterized by
a monotonically decreasing Hubble parameter, the relative
contribution
$\left|\alpha_\epsilon/\alpha_\delta\right|
H^{2(\delta-\epsilon)}$
decreases with time for $\delta>\epsilon$ and increases for
$\delta<\epsilon$. Consequently, the perturbative condition
(\ref{tagh}) is satisfied throughout the inflationary epoch
provided that it holds at its onset for $\delta>\epsilon$,
or at its termination for $\delta<\epsilon$. For
$\delta=\epsilon$, the ratio is time-independent and the
two contributions can be combined into a single power-law
term. In what follows, we restrict our analysis to the
parameter regime in which the perturbative condition remains
valid throughout the inflationary period under consideration\footnote{In particular, this condition is identically satisfied in
the reduced model with $\alpha_\epsilon=0$, which will be
considered in the numerical analysis below.}.

At zeroth order, neglecting the subdominant term, Eq.~(\ref{eq:main}) reduces to
\begin{equation}\label{x}
    \alpha_{\delta} H_0^{4-2\delta}=X,
\end{equation}
where $X=\frac{8\pi G}{3}\rho$.
To determine the first-order correction, we write
\begin{equation}
    H = H_0 + \Delta H,
    \qquad |\Delta H| \ll H_0,
\end{equation}
and substitute this into Eq.~(\ref{eq:main}). Expanding each power-law term to first order in $\Delta H/H_0$, we obtain
\begin{equation}
    X \left(1 + (4-2\delta)\frac{\Delta H}{H_0}\right)
    + \alpha_\epsilon H_0^{4-2\epsilon}
    \left(1 + (4-2\epsilon)\frac{\Delta H}{H_0}\right) = X.
\end{equation}

After canceling $X$ from both sides and collecting terms proportional to $\Delta H/H_0$, we arrive at
\begin{equation}
    \frac{\Delta H}{H_0}
    \Big[ X(4-2\delta) + \alpha_\epsilon H_0^{4-2\epsilon}(4-2\epsilon) \Big]
    = - \alpha_\epsilon H_0^{4-2\epsilon}.
\end{equation}

By neglecting the second term in the bracket and using Eq.~(\ref{x}), one obtains
\begin{equation}
    \frac{\Delta H}{H_0} \approx
    - \frac{\alpha_\epsilon}{\alpha_\delta (4-2\delta)}\,
    H_0^{2\delta-2\epsilon},
\end{equation}
so that the first-order corrected Hubble parameter becomes
\begin{equation}\label{y}
    H = H_0 \left(1 - \frac{\alpha_\epsilon}{\alpha_\delta (4-2\delta)}\,
    H_0^{2\delta-2\epsilon}\right).
\end{equation}
In the limit \(\alpha_\varepsilon\to0\), the correction term vanishes, and Eq.~(\ref{y}) reduces to the zeroth-order solution \(H_0=(8\pi G\rho/3\alpha_\delta)^{1/(4-2\delta)}\). For \(\delta=1\) and \(\alpha_\delta=1\), this further reduces to the standard Friedmann relation \(H^2=8\pi G\rho/3\). Finally, using the slow-roll approximation \(\rho\simeq V(\phi)\), we obtain the Hubble parameter in terms of the inflaton potential as
\begin{equation}\label{h}
    H \approx \left( \frac{8\pi G V}{3\alpha_\delta} \right)^{\frac{1}{4-2\delta}}
    - \frac{\alpha_\epsilon}{\alpha_\delta (4-2\delta)}
    \left( \frac{8\pi G V}{3\alpha_\delta} \right)^{\frac{1+2\delta-2\epsilon}{4-2\delta}} .
\end{equation}
Taking the time derivative of the first Friedmann equation (\ref{eq:main}) with respect to $t$ and substituting the continuity equation (\ref{cont}) and the definitions in Eq.~(\ref{pp}), the second Friedmann equation takes the following form
\begin{equation}\label{doth}
    \dot{H} \approx \frac{-8\pi G\dot{\phi}^2}{\alpha_\delta (4-2\delta)} \left[ \frac{1}{H^{2-2\delta}} - \frac{\alpha_\epsilon (4-2\epsilon)}{\alpha_\delta (4-2\delta) H^{2-4\delta+2\epsilon}} \right]
\end{equation}
Therefore, by substituting Eqs.~(\ref{h}) and (\ref{doth}) into definition (\ref{slow1}), the parameter $\epsilon$ can be written as
    \begin{equation}\label{ep1}
        \begin{aligned}
            \epsilon_{\rm sr}(\phi) \approx{}&
            \frac{4\pi G\,\dot{\phi}^{\,2}}{\alpha_{\delta}(2-\delta)}
            \Bigg[
            \left( \frac{8\pi G V}{3\alpha_\delta} \right)^{-1}
            \\
            &\quad + \frac{\alpha_\epsilon(\epsilon-\delta)}{\alpha_\delta(2-\delta)}
            \left( \frac{8\pi G V}{3\alpha_\delta} \right)^{\frac{2\delta-\epsilon-2}{2-\delta}}
            \Bigg]
        \end{aligned}
    \end{equation}
We now investigate the inflaton dynamics driven by the Starobinsky potential \cite{Piattella2018},
\begin{equation} \label{pot}
    V(\phi) = V_0 \left[ 1 - \exp\left(-\lambda \phi\right) \right]^2,
\end{equation}
with $V_0 \equiv \frac{3}{4} M^2 M_{\text{Pl}}^2$ and $\lambda \equiv \sqrt{2/3}\, M_{\text{Pl}}^{-1}$. Here, $M_{\text{Pl}}$ determines the gravitational scale of the theory, whereas $M$ sets the characteristic energy scale of inflation. This model can be regarded as an effective field theory description arising from $R^2$ corrections to the Einstein--Hilbert action, which naturally appear upon coupling quantum fields to a classical gravitational background~\cite{Piattella2018}.
\\  To derive analytical results for the inflationary indices, we express the field derivatives $\dot{\phi}$ and $\ddot{\phi}$ in terms of $\phi$. With the first slow-roll condition from Eq.~\eqref{SRC}, the equation of motion \eqref{KG} simplifies to
\begin{equation}
    \dot{\phi} \simeq -\frac{V_{,\phi}}{3H}.
\end{equation}
By using Eqs.~\eqref{h} and~\eqref{pot}, we arrive at
\begin{multline}\label{phodot}
    \dot{\phi} \simeq
    -\frac{2\lambda V_0 e^{-\lambda \phi}}{3}
    \left( \frac{8\pi G V_0}{3\alpha_\delta} \right)^{-\frac{1}{4-2\delta}}
    (1-e^{-\lambda \phi})^{\frac{1-\delta}{2-\delta}}
    \\
    \times
    \left[
    1 +
    \frac{\alpha_\epsilon}{\alpha_\delta (4-2\delta)}
    \left( \frac{8\pi G V_0}{3\alpha_\delta} \right)^{\frac{\delta-\epsilon}{2-\delta}}
    (1-e^{-\lambda \phi})^{\frac{2(\delta-\epsilon)}{2-\delta}}
    \right]
\end{multline}

Using this relation in Eq.~\eqref{ep1} and performing some algebra, we obtain
\begin{equation}
    \begin{aligned}
        \epsilon_{\rm sr}(\phi) \approx{}&
        \frac{2\lambda^2 V_0 e^{-2\lambda\phi}}{3(2-\delta)}
        \Bigg[
        \left(\frac{8\pi G V_0}{3\alpha_\delta}\right)^{-\frac{1}{2-\delta}}
        (1-e^{-\lambda\phi})^{-\frac{2}{2-\delta}}
        \\[-1mm]
        &\quad +\frac{\alpha_\varepsilon(\varepsilon-\delta+1)}
        {\alpha_\delta(2-\delta)}
        \left(\frac{8\pi G V_0}{3\alpha_\delta}\right)^{\frac{\delta-\varepsilon-1}{2-\delta}}
        \\
        &\quad\quad (1-e^{-\lambda\phi})^{\frac{2(\delta-\varepsilon-1)}{2-\delta}}
        \Bigg].
    \end{aligned}
\end{equation}
At this stage, it is worth noting that the two-power structure of
the generalized entropy \eqref{Sde} allows for distinct scaling
regimes, with the Tsallis-like cosmology emerging as a particular
limit of the modified background dynamics. While the preceding
analytical derivation incorporates the first-order corrections
associated with the subdominant entropy contribution, the
following numerical analysis is performed at leading order by
setting $\alpha_\epsilon=0$. Within this sector, we investigate
the inflationary dynamics driven by the Starobinsky potential,
establishing a reference scenario for quantifying the effects of
the second entropy contribution.

Under the condition given in Eq.~\eqref{tagh}, the second Hubble
slow-roll parameter follows at leading order from
Eqs.~(\ref{slow2}), (\ref{h}), (\ref{doth}), and (\ref{pot}) as
\begin{equation}
    \eta_{sr}(\phi) \simeq -\frac{2\lambda^2 V_0}{3} \left( \frac{8\pi G V_0}{3\alpha_\delta} \right)^{-\frac{1}{2-\delta}} e^{-\lambda \phi}
     (1-e^{-\lambda\phi})^{-\frac{\delta}{2-\delta}}.
\end{equation}
The inflationary epoch is assumed to end when the first Hubble
slow-roll parameter reaches unity, \(\epsilon_{\rm
sr}(\phi_f)=1\). Accordingly, the inflaton field value at the end
of inflation, \(\phi_f\), is determined numerically by solving
this condition for each value of the generalized entropy parameter
\(\delta\). In our analysis, we adopt the reduced Planck mass
\(M_{\rm Pl}=2.435\times10^{18}\,\mathrm{GeV}\), satisfying \(8\pi
G=M_{\rm Pl}^{-2}\), and fix the Starobinsky potential parameters
to \(V_0=(3/4)\times10^{-10}M_{\rm Pl}^{4}\) and
\(\lambda=\sqrt{2/3}\,M_{\rm Pl}^{-1}\). The chosen potential
normalization corresponds to the characteristic inflationary mass
scale \(M=10^{-5}M_{\rm Pl}\), motivated by the standard
Starobinsky scenario. For the numerical analysis, we adopt the
normalization $\gamma_\delta=(4G)^{-\delta}$, which reproduces the
Bekenstein--Hawking entropy at $\delta=1$ at leading order.
Accordingly, the coefficient of the modified Friedmann equation is
given by
\(\alpha_\delta=\frac{\delta}{2-\delta}(8\pi^2)^{\delta-1}M_{\rm
Pl}^{2\delta-2}\). With this normalization, $\delta$ is the only
free entropy parameter entering the numerical analysis at leading
order under the  condition given in Eq.~\eqref{tagh}. We consider
the domain $0<\delta<2$. Since the end-of-inflation condition
depends on \(\delta\) but not explicitly on the number of e-folds
\(N\), the resulting value of \(\phi_f\) is the same for \(N=50\),
\(55\), and \(60\) at fixed \(\delta\).

The inflationary expansion between horizon crossing and the end of inflation is characterized by the number of e-folds~\cite{Carrol},
\begin{equation}\label{N}
    N = \int_{t_c}^{t_f} H(t) \, dt,
\end{equation}
\\where \(t_c\) and \(t_f\) denote the horizon-crossing time of the reference perturbation mode
and the end of inflation, respectively. Using the scalar field as the integration variable, this expression becomes
\begin{table}[t]
\caption{{Inflaton field values in reduced Planck units at the end of inflation ($\phi_f$) and at horizon crossing ($\phi_c$) for $N=50$, $55$, and $60$,
obtained at leading order under the condition given in Eq.~\eqref{tagh}.}}
    \label{tab:fields}
    \centering
    \scriptsize
    \setlength{\tabcolsep}{2.5pt}
    \renewcommand{\arraystretch}{0.95}
    \begin{ruledtabular}
        \begin{tabular}{ccccc}
            $\delta$ & $\phi_f/M_{\rm Pl}$ & \multicolumn{3}{c}{$\phi_c/M_{\rm Pl}$} \\
            \cline{3-5}
            & & $N=50$ & $N=55$ & $N=60$ \\
            \hline
            0.80 & 0.05795 & 0.80463 & 0.84409 & 0.88154 \\
            0.81 & 0.06759 & 0.90400 & 0.94716 & 0.98804 \\
            0.82 & 0.07876 & 1.01373 & 1.06076 & 1.10523 \\
            0.83 & 0.09170 & 1.13449 & 1.18556 & 1.23375 \\
            0.84 & 0.10665 & 1.26696 & 1.32219 & 1.37421 \\
            0.85 & 0.12392 & 1.41175 & 1.47125 & 1.52717 \\
            0.86 & 0.14381 & 1.56944 & 1.63327 & 1.69313 \\
            0.87 & 0.16666 & 1.74053 & 1.80870 & 1.87251 \\
            0.88 & 0.19287 & 1.92544 & 1.99794 & 2.06566 \\
            0.89 & 0.22284 & 2.12449 & 2.20125 & 2.27281 \\
            0.90 & 0.25702 & 2.33793 & 2.41883 & 2.49410 \\
            0.91 & 0.29588 & 2.56586 & 2.65075 & 2.72958 \\
            0.92 & 0.33991 & 2.80831 & 2.89699 & 2.97919 \\
            0.93 & 0.38963 & 3.06518 & 3.15742 & 3.24277 \\
            0.94 & 0.44556 & 3.33629 & 3.43184 & 3.52010 \\
            0.95 & 0.50823 & 3.62138 & 3.71994 & 3.81086 \\
            0.96 & 0.57817 & 3.92010 & 4.02140 & 4.11470 \\
            0.97 & 0.65587 & 4.23209 & 4.33583 & 4.43125 \\
            0.98 & 0.74181 & 4.55693 & 4.66281 & 4.76010 \\
            0.99 & 0.83645 & 4.89420 & 5.00196 & 5.10085 \\
            1.00 & 0.94018 & 5.24351 & 5.35287 & 5.45315 \\
            1.01 & 1.05334 & 5.60447 & 5.71520 & 5.81665 \\
            1.02 & 1.17621 & 5.97676 & 6.08863 & 6.19107 \\
            1.03 & 1.30901 & 6.36009 & 6.47292 & 6.57618 \\
            1.04 & 1.45188 & 6.75425 & 6.86786 & 6.97179 \\
            1.05 & 1.60492 & 7.15907 & 7.27332 & 7.37780 \\
            1.06 & 1.76814 & 7.57446 & 7.68923 & 7.79415 \\
            1.07 & 1.94150 & 8.00039 & 8.11558 & 8.22085 \\
            1.08 & 2.12490 & 8.43688 & 8.55241 & 8.65797 \\
            1.09 & 2.31823 & 8.88404 & 8.99983 & 9.10561 \\
            1.10 & 2.52133 & 9.34200 & 9.45800 & 9.56395 \\
        \end{tabular}
    \end{ruledtabular}
\end{table}

\begin{equation} \label{N2}
    N = \int_{\phi_c}^{\phi_f} \frac{H}{\dot{\phi}} \, d\phi,
\end{equation}
\\where \(\phi_c=\phi(t_c)\) and \(\phi_f=\phi(t_f)\). At leading order under the condition
    given in Eq.~\eqref{tagh}, the modified Friedmann
    equation, together with the slow-roll relation
    $\dot{\phi}\simeq -V_{,\phi}/(3H)$ and the
    Starobinsky potential, gives

\begin{equation}\label{ew}
    N\simeq{}
    \frac{3}{2\lambda V_0}
    \left(\frac{8\pi GV_0}{3\alpha_\delta}\right)^{\frac{1}{2-\delta}}\\
    \times\int_{\phi_f}^{\phi_c}
    e^{\lambda\phi}
    (1-e^{-\lambda\phi})^{\frac{\delta}{2-\delta}}
    \,d\phi.
\end{equation}

\begin{table*}[t]
\caption{Predicted tensor-to-scalar ratio $r$ and scalar spectral index $n_s$ at horizon crossing for $N=50$, $55$, and $60$,
evaluated at leading order under the condition given in Eq.~\eqref{tagh}.}
    \label{tab:observables_all}
    \centering
    \footnotesize
    \setlength{\tabcolsep}{5pt}
    \renewcommand{\arraystretch}{1.03}
    \begin{ruledtabular}
        \begin{tabular}{ccccccc}
            $\delta$ & \multicolumn{2}{c}{$N=50$} & \multicolumn{2}{c}{$N=55$} & \multicolumn{2}{c}{$N=60$} \\
            & $r$ & $n_s$ & $r$ & $n_s$ & $r$ & $n_s$ \\
            \hline
            0.80 & 0.09509 & 0.96298 & 0.08430 & 0.96638 & 0.07545 & 0.96921 \\
            0.81 & 0.08929 & 0.96317 & 0.07896 & 0.96655 & 0.07050 & 0.96937 \\
            0.82 & 0.08328 & 0.96336 & 0.07344 & 0.96672 & 0.06540 & 0.96951 \\
            0.83 & 0.07709 & 0.96353 & 0.06779 & 0.96687 & 0.06021 & 0.96964 \\
            0.84 & 0.07079 & 0.96368 & 0.06206 & 0.96700 & 0.05497 & 0.96975 \\
            0.85 & 0.06445 & 0.96381 & 0.05633 & 0.96710 & 0.04974 & 0.96984 \\
            0.86 & 0.05814 & 0.96391 & 0.05064 & 0.96717 & 0.04458 & 0.96989 \\
            0.87 & 0.05194 & 0.96396 & 0.04509 & 0.96721 & 0.03957 & 0.96992 \\
            0.88 & 0.04592 & 0.96398 & 0.03972 & 0.96721 & 0.03475 & 0.96990 \\
            0.89 & 0.04017 & 0.96395 & 0.03462 & 0.96717 & 0.03018 & 0.96985 \\
            0.90 & 0.03473 & 0.96387 & 0.02983 & 0.96709 & 0.02593 & 0.96977 \\
            0.91 & 0.02969 & 0.96375 & 0.02541 & 0.96696 & 0.02201 & 0.96964 \\
            0.92 & 0.02507 & 0.96359 & 0.02138 & 0.96680 & 0.01847 & 0.96949 \\
            0.93 & 0.02092 & 0.96339 & 0.01778 & 0.96661 & 0.01531 & 0.96931 \\
            0.94 & 0.01724 & 0.96316 & 0.01460 & 0.96640 & 0.01254 & 0.96911 \\
            0.95 & 0.01403 & 0.96290 & 0.01185 & 0.96616 & 0.01015 & 0.96889 \\
            0.96 & 0.01128 & 0.96263 & 0.00950 & 0.96592 & 0.00811 & 0.96867 \\
            0.97 & 0.00896 & 0.96236 & 0.00753 & 0.96567 & 0.00641 & 0.96845 \\
            0.98 & 0.00704 & 0.96208 & 0.00590 & 0.96543 & 0.00501 & 0.96823 \\
            0.99 & 0.00546 & 0.96182 & 0.00457 & 0.96520 & 0.00388 & 0.96802 \\
            1.00 & 0.00419 & 0.96157 & 0.00350 & 0.96498 & 0.00296 & 0.96783 \\
            1.01 & 0.00318 & 0.96134 & 0.00265 & 0.96478 & 0.00224 & 0.96765 \\
            1.02 & 0.00239 & 0.96113 & 0.00199 & 0.96460 & 0.00168 & 0.96749 \\
            1.03 & 0.00178 & 0.96095 & 0.00148 & 0.96444 & 0.00125 & 0.96735 \\
            1.04 & 0.00131 & 0.96078 & 0.00109 & 0.96430 & 0.00092 & 0.96723 \\
            1.05 & 0.00096 & 0.96064 & 0.00079 & 0.96418 & 0.00067 & 0.96713 \\
            1.06 & 0.00069 & 0.96052 & 0.00057 & 0.96408 & 0.00048 & 0.96704 \\
            1.07 & 0.00049 & 0.96042 & 0.00041 & 0.96399 & 0.00034 & 0.96697 \\
            1.08 & 0.00035 & 0.96034 & 0.00029 & 0.96392 & 0.00024 & 0.96691 \\
            1.09 & 0.00025 & 0.96027 & 0.00020 & 0.96387 & 0.00017 & 0.96686 \\
            1.10 & 0.00017 & 0.96022 & 0.00014 & 0.96382 & 0.00012 & 0.96682 \\
        \end{tabular}
    \end{ruledtabular}
\end{table*}
In inflationary cosmology, the number of e-folds between horizon
crossing and the end of inflation is typically taken to be around
\(N\simeq50-60\), depending on the details of the reheating phase
\cite{Piattella2018}. To investigate the dependence of the
inflationary dynamics on the number of e-folds, we consider three
representative values, \(N=50\), \(55\), and \(60\). For each
value of the generalized entropy parameter \(\delta\), we first
determine \(\phi_f\) from the end-of-inflation condition
\(\epsilon_{\rm sr}(\phi_f)=1\) within the slow-roll
approximation. The importance of accurately determining the end of
inflation and its impact on inflationary predictions has recently
been discussed in \cite{Kaur2024,Nandi2026}. We then solve
Eq.~(\ref{ew}) numerically to determine the corresponding
horizon-crossing field value \(\phi_c\) for each choice of \(N\).
These field values are subsequently used to evaluate the slow-roll
parameters \(\epsilon_{\rm sr}(\phi_c)\) and \(\eta_{\rm
sr}(\phi_c)\), from which the inflationary observables \(r\) and
\(n_s\) are calculated using the adopted standard slow-roll
expressions. The resulting numerical predictions allow us to
examine the dependence on both \(N\) and \(\delta\) and to assess
their phenomenological compatibility with observational
constraints. The numerical results for the inflaton field values
at the end of inflation and at horizon crossing, together with the
corresponding inflationary observables for \(N=50\), \(55\), and
\(60\), are summarized in Tables~\ref{tab:fields} and
\ref{tab:observables_all}, respectively.
\\To assess the observational compatibility of the model, we
confront the predicted inflationary observables with the
constraints on the tensor-to-scalar ratio and the scalar spectral
index. Specifically, we adopt the upper bound on \(r\) obtained
from the combination of Planck PR4, BICEP/Keck BK18, and
complementary cosmological data ~\cite{ConPlanck}, \be r<0.032
\hspace{0.8cm} (95\%\,\, \mathrm{CL})\,, \label{rb} \ee together
with the approximate constraint on the scalar spectral index
~\cite{Planck:2018vyg}, \be \label{nsb} n_s=0.965\pm 0.004
\,\,\,\,\,\,\, (68\%\,\, \mathrm{CL})\,. \ee Following the Tsallis
entropy formulation discussed in Ref.~\cite{SheT1}, we restrict
the generalized entropy parameter to the theoretical domain
$0<\delta<2$. This restriction is consistent with the structure of
our modified Friedmann equations, since the coefficient
$\alpha_\delta$ contains a factor $1/(2-\delta)$, which becomes
singular at $\delta=2$. Within this theoretically motivated
domain, we focus on the interval $0.80\leq\delta\leq1.10$, with a
numerical step size of $\Delta\delta=0.01$. We simultaneously
impose the observational constraints \(0.961\leq n_s\leq0.969\)
and \(r<0.032\) on the theoretical predictions for \(N=50\),
\(55\), and \(60\). By selecting the parameter values satisfying
both constraints, we identify the phenomenologically allowed
ranges of \(\delta\). Specifically, the allowed intervals within
the investigated numerical grid are \(0.91\leq\delta\leq1.02\) for
\(N=50\), \(0.90\leq\delta\leq1.10\) for \(N=55\), and
\(0.95\leq\delta\leq1.10\) for \(N=60\).

For \(N=50\), the lower boundary of the allowed interval is
determined by the constraint on \(r\), while the upper boundary
arises from the lower observational limit on \(n_s\). For
\(N=55\), the constraint on \(r\) determines the lower boundary,
whereas both observational constraints remain satisfied up to the
largest value of \(\delta\) considered in the numerical analysis.
For \(N=60\), the lower boundary is instead determined by the
upper observational limit on \(n_s\), while the corresponding
tensor-to-scalar ratio already satisfies the observational bound.
The numerical results presented in Table~\ref{tab:observables_all}
show that the inflationary observables depend significantly on the
generalized entropy parameter \(\delta\) and the number of e-folds
\(N\). In particular, the tensor-to-scalar ratio \(r\) decreases
monotonically as \(\delta\) increases over the investigated
interval, indicating a substantial reduction in the
tensor-to-scalar power ratio. In contrast, the scalar spectral
index \(n_s\) initially increases with \(\delta\) and then
decreases, with the location of its maximum depending on \(N\).

These results indicate that the phenomenologically allowed range
of the generalized entropy parameter \(\delta\) depends on the
number of e-folds \(N\). In particular, the allowed interval
becomes broader when \(N\) increases from 50 to 55, whereas for
\(N=60\), the lower boundary shifts toward larger values of
\(\delta\), resulting in a narrower allowed interval within the
investigated parameter range. This behavior reflects the combined
influence of the generalized entropy parameter and the number of
e-folds on the scalar and tensor observables, highlighting the
importance of simultaneously imposing the observational
constraints on \(n_s\) and \(r\).
\section{Conclusion and discussion \label{Con}}
In this work, we have investigated the cosmological implications
of a recently proposed generalized entropy framework, with
particular emphasis on slow-roll inflation. Starting from the
two-term entropy-area relation, we reviewed the corresponding
modified Friedmann equations previously obtained from the first
law of thermodynamics at the apparent horizon. We then applied
Padmanabhan's emergent space approach and showed that it
reproduces the same modified Friedmann equations under the adopted
assumptions. This agreement establishes the consistency of the two
thermodynamic descriptions within the framework considered.

We also examined the generalized second law of thermodynamics by
considering the combined entropy of the apparent horizon and the
matter enclosed within it. Under the local equilibrium assumption
and for positive entropy coefficients and deformation parameters,
the total entropy was found to be non-decreasing during the
expanding cosmic evolution. This result supports the thermodynamic
consistency of the generalized entropy framework under the
conditions considered.

The main focus of our analysis was the inflationary
dynamics driven by the Starobinsky potential.
Within the two-term generalized
    entropy framework, we derived approximate expressions
    for the Hubble parameter and the first Hubble
    slow-roll parameter. For the numerical analysis,
    we considered the regime in which the
    $\delta$-dependent contribution dominates the
    modified Friedmann equation. Under this condition,
    the leading-order inflationary dynamics are
    equivalent to those of a single-power Tsallis-like
    entropy model. We numerically determined the
    inflaton field values at the end of inflation and
    at horizon crossing for $N=50$, $55$, and $60$.

Our numerical results show that the generalized entropy parameter
has a significant effect on the inflationary predictions. In
particular, the tensor-to-scalar ratio \(r\) decreases
monotonically with increasing \(\delta\) over the investigated
interval, while the scalar spectral index \(n_s\) exhibits a
non-monotonic dependence on \(\delta\). The resulting predictions
also depend on the number of e-folds, demonstrating that the
observationally allowed parameter ranges are sensitive to both the
entropy deformation and the duration of inflation. To assess the
observational compatibility of the model, we imposed the
constraints \(0.961\leq n_s\leq0.969\) and \(r<0.032\). Within the
numerical grid \(0.80\leq\delta\leq1.10\), with a step size of
\(\Delta\delta=0.01\), the parameter values satisfying both
constraints were found to lie in the intervals
\(0.91\leq\delta\leq1.02\) for \(N=50\),
\(0.90\leq\delta\leq1.10\) for \(N=55\), and
\(0.95\leq\delta\leq1.10\) for \(N=60\). These results indicate
that the reduced generalized entropy model can yield inflationary
predictions compatible with the adopted observational bounds. The
reported intervals are restricted to the investigated numerical
domain and should not be interpreted as exhaustive constraints
over the full parameter space.

An important distinction from earlier studies of entropy-modified
inflation is the choice of the Starobinsky potential, rather than
the power-law potentials considered in previous analyses of Barrow
entropy-based cosmology. The present results therefore extend the
investigation of entropy-modified inflation to a plateau-type
potential and illustrate how changes in the entropy-area relation
can influence the predicted inflationary observables.

Finally, it should be emphasized that the observational analysis
was performed using the standard slow-roll relations for \(n_s\)
and \(r\) as phenomenological assumptions. A complete treatment of
cosmological perturbations within the modified gravitational
framework was not developed. Furthermore, the numerical
constraints were obtained in the regime where the contribution
proportional to $\alpha_\epsilon$ is subdominant.
    Although this contribution was retained in the
    perturbative treatment of the background dynamics,
    its effects on the inflationary observables were
    neglected at leading order. A full numerical analysis
    of both entropy contributions and a consistent
    derivation of the scalar and tensor perturbation
    equations are left for future work.

\acknowledgments{We are grateful to the Research Council of Shiraz
University. The work of A. Sheykhi is based upon research grant by
Shiraz University under grant No. 5LPP2M82894. The research of GGL
is supported by the postdoctoral fellowship program of the
University of Lleida. GGL gratefully acknowledges the contribution
of the LISA Cosmology Working Group (CosWG), as well as support
from the COST Actions CA21136 - \textit{Addressing observational
tensions in cosmology with systematics and fundamental physics
(CosmoVerse)} - CA23130, \textit{Bridging high and low energies in
search of quantum gravity (BridgeQG)} and CA21106 - \textit{COSMIC
WISPers in the Dark Universe: Theory, astrophysics and experiments
(CosmicWISPers)}. At the final stage of this work the authors used
AI tools to enhance readability and language.}


\begin{thebibliography}{99}
  \bibitem{Luciano2026} G. G. Luciano and E. N. Saridakis, \textit{New modified cosmology from a new generalized entropy},
    Phys. Lett. B {\bf 879}, 140703 (2026), [arXiv:2602.20004].

    \bibitem{Guth} A.~H.~Guth,
{\it{The Inflationary Universe: A Possible Solution to the Horizon and Flatness Problems,}}
    Phys. Rev. D \textbf{23}, 347 (1981).

    \bibitem{Linde}  A.~D.~Linde,
    {\it{A New Inflationary Universe Scenario: A Possible Solution of the Horizon, Flatness, Homogeneity, Isotropy and Primordial Monopole Problems,}}
    Phys. Lett. B \textbf{108}, 389 (1982).

    \bibitem{Staro}  A.~A.~Starobinsky,{\it{ A New Type of Isotropic Cosmological Models Without Singularity,}}
    Phys. Lett. B \textbf{91}, 99 (1980).

    \bibitem{Jacobson:1995ab} T. Jacobson, \textit{Thermodynamics of space-time: The Einstein equation of state}, Phys. Rev. Lett. {\bf 75}, 1260 (1995), [arXiv:gr-qc/9504004].

    \bibitem{Padmanabhan:2003gd} T. Padmanabhan, \textit{Gravity and the thermodynamics of horizons}, Phys. Rept. {\bf 406}, 49 (2005), [arXiv:gr-qc/0311036].

    \bibitem{Padmanabhan:2009vy} T. Padmanabhan, \textit{Thermodynamical Aspects of Gravity: New insights}, Rept. Prog. Phys. {\bf 73}, 046901 (2010), [arXiv:0911.5004].

    \bibitem{Frolov:2002va} A. V. Frolov and L. Kofman, \textit{Inflation and de Sitter thermodynamics}, JCAP {\bf 05}, 009 (2003), [arXiv:hep-th/0212327].

    \bibitem{Cai:2005ra} R. Cai and S. P. Kim, \textit{First law of thermodynamics and Friedmann equations of Friedmann-Robertson-Walker universe}, JHEP {\bf 02}, 050 (2005), [arXiv:hep-th/0501055].

    \bibitem{Akbar:2006kj} M. Akbar and R. Cai, \textit{Thermodynamic Behavior of Friedmann Equations at Apparent Horizon of FRW Universe}, Phys. Rev. D {\bf 75}, 084003 (2007), [arXiv:hep-th/0609128].

    \bibitem{Ver}  E. Verlinde, \textit{On the Origin of Gravity and the Laws of Newton}, JHEP {\bf1104}, 029 (2011), [arXiv:1001.0785].
    \bibitem{Cai3} R. G. Cai, L. M. Cao and N. Ohta, \textit{Friedmann equations from entropic force,} Phys. Rev. D
    {\bf81}, 061501 (2010), [arXiv:1001.3470].

    \bibitem{sheyECFE} A. Sheykhi, \textit{Entropic corrections to Friedmann equations}, Phys. Rev. D {\bf81}, 104011 (2010), [arXiv:1004.0627].

    \bibitem{Visser} Matt Visser, \textit{Conservative entropic forces}, JHEP {\bf1110}, 140 (2011), [arXiv:1108.5240].

    \bibitem{SRM} A. Sheykhi, H. Moradpour, N. Riazi,  \textit{Lovelock gravity from
        entropic force},  Gen. Relativ. Gravit. {\bf45},  1033 (2013),  [arXiv:1109.3631].

    \bibitem{RevLuc}E.~N.~Saridakis, G.~G.~Luciano, A.~Lymperis and E.~C.~Telali,
\textit{Entropy applications in cosmology: spacetime
thermodynamics, holographic dark energy, entropic gravity and
beyond-a review,} [arXiv:2609.28331].

\bibitem{PadEm} T. Padmanabhan, \textit{Emergence and Expansion of Cosmic Space as due to the Quest for Holographic Equipartition}, [arXiv:1206.4916].

\bibitem{CaiEm}  R. G. Cai, \textit{Emergence of Space and Spacetime Dynamics of Friedmann-Robertson-Walker Universe},
    JHEP {\bf11}, 016  (2012), [arXiv:1207.0622].

    \bibitem{Yang}  K. Yang, Y. X. Liu and Y. Q. Wang, \textit{Emergence of Cosmic Space and the Generalized Holographic Equipartition},
    Phys. Rev. D {\bf86}, 104013 (2012), [arXiv:1207.3515].

    \bibitem{Sheyem}  A. Sheykhi, \textit{Friedmann equations from emergence of cosmic
        space}, Phys. Rev. D {\bf87}, 061501 (2013), [arXiv:1304.3054].

\bibitem{CaiLM} R. G. Cai, L. M. Cao and Y. P. Hu, \textit{Corrected Entropy-Area Relation and Modified Friedmann Equations},  JHEP {\bf0808}, 090 (2008),
    [arXiv:0807.1232].


\bibitem{SheT1} A. Sheykhi, \textit{Modified Friedmann Equations
            from Tsallis Entropy}, Phys. Lett. B {\bf785}, 118 (2018), [arXiv:1806.03996].

    \bibitem{Odin1}  S.~Nojiri, S.~D.~Odintsov and E.~N.~Saridakis,\textit{Modified cosmology from extended entropy with varying exponent}
    Eur.\ Phys.\ J.\ C {\bf 79}, no.3, 242 (2019), [arXiv:1903.03098].



    \bibitem{SheT2} A. Sheykhi, \textit{New explanation for
        accelerated expansion and flat galactic rotation curves }, Eur.
    Phys. J. C {\bf80}, 25 (2020), [1912.08693].

    \bibitem{Emm2} E. N. Saridakis, \textit{Modified cosmology through spacetime
        thermodynamics and Barrow horizon entropy,} JCAP {\bf07}, 031
    (2020), [arXiv:2006.01105].

    \bibitem{SheB1} A. Sheykhi, \textit{Barrow entropy corrections to Firedmann
        equations}, Phys Rev D {\bf103}, 123503 (2021),  [arXiv:2102.06550].

    \bibitem{SheB2} A. Sheykhi, \textit{Modified cosmology through Barrow
        entropy}, Phys.  Rev.  D. {\bf107}, 023505 (2023), [arXiv:2210.12525].

    \bibitem{Odin2} S.~Nojiri, S.~D.~Odintsov and V.~Faraoni, \textit{From nonextensive statistics
        and black hole entropy to the holographic dark universe}, Phys.
    Rev. D \textbf{105}, 044042 (2022), [arXiv:2201.02424].

    \bibitem{Odin3} S. Nojiri, Sergei D. Odintsov, T. Paul, \textit{Early and late universe holographic cosmology from a new generalized
        entropy}, Phys. Lett. B {\bf831}, 137189 (2022), [arXiv:2205.08876].

\bibitem{Odin4} Sergei D. Odintsov, T. Paul, \textit{A non-singular generalized entropy and its implications on bounce cosmology}, Phys. Dark Univ. {\bf39},
101159 (2023), [arXiv:2212.05531].

\bibitem{Odin5} Sergei D. Odintsov, T. Paul, \textit{Generalised (non-singular) entropy functions with applications to cosmology and black holes},
Frontiers of Fundamental Physics FFP16, 165 (2022),
[arXiv:2301.01013].

\bibitem{Lymperis:2018iuz} A. Lymperis and E. N. Saridakis, \textit{Modified cosmology through nonextensive horizon thermodynamics}, Eur. Phys. J. C {\bf 78}, 993 (2018), [arXiv:1806.04614].

\bibitem{Moradpour:2016rcy} H. Moradpour, \textit{Implications, consequences and interpretations of generalized entropy in the cosmological setups}, Int. J. Theor. Phys. {\bf 55}, 4176 (2016), [arXiv:1601.05014].

\bibitem{Moradpour:2017ycq} H. Moradpour, A. Bonilla, E. M. C. Abreu, and J. A. Neto, \textit{Accelerated cosmos in a nonextensive setup}, Phys. Rev. D {\bf 96}, 123504 (2017), [arXiv:1711.08338].

\bibitem{Moradpour:2018ivi} H. Moradpour, S. A. Moosavi, I. P. Lobo, J. P. Morais Gra\c{c}a, A. Jawad, and I. G. Salako, \textit{Thermodynamic approach to holographic dark energy and the R\'enyi entropy}, Eur. Phys. J. C {\bf 78}, 829 (2018), [arXiv:1803.02195].

\bibitem{MohseniSadjadi:2010nu} H. Mohseni Sadjadi and M. Jamil, \textit{Generalized second law of thermodynamics for FRW cosmology with logarithmic correction}, EPL {\bf 92}, 69001 (2010), [arXiv:1002.3588].

\bibitem{Bamba:2018zil} K. Bamba, A. Jawad, S. Rafique, and H. Moradpour, \textit{Thermodynamics in Rastall Gravity with Entropy Corrections}, Eur. Phys. J. C {\bf 78}, 986 (2018), [arXiv:1812.00753].

\bibitem{Nojiri:2019itp} S. Nojiri, S. D. Odintsov, E. N. Saridakis, and R. Myrzakulov, \textit{Correspondence of cosmology from non-extensive thermodynamics with fluids of generalized equation of state}, Nucl. Phys. B {\bf 950}, 114850 (2020), [arXiv:1911.03606].

\bibitem{Hernandez-Almada:2021rjs} A. Hern\'andez-Almada, G. Leon, J. Maga\~na, M. A. Garc\'\i{}a-Aspeitia, V. Motta, E. N. Saridakis, K. Yesmakhanova, and A. D. Millano, \textit{Observational constraints and dynamical analysis of Kaniadakis horizon-entropy cosmology}, Mon. Not. Roy. Astron. Soc. {\bf 512}, 5122--5134 (2022), [arXiv:2112.04615].

\bibitem{Asghari:2021bqa} M. Asghari and A. Sheykhi, \textit{Observational constraints of the modified cosmology through Barrow entropy}, Eur. Phys. J. C {\bf 82}, 388 (2022), [arXiv:2110.00059].

\bibitem{Nojiri:2021jxf} S. Nojiri, S. D. Odintsov, and T. Paul, \textit{Barrow entropic dark energy: A member of generalized holographic dark energy family}, Phys. Lett. B {\bf 825}, 136844 (2022), [arXiv:2112.10159].

\bibitem{Giardino:2020myz} S. Giardino and V. Salzano, \textit{Cosmological constraints on the Generalized Uncertainty Principle from modified Friedmann equations}, Eur. Phys. J. C {\bf 81}, 110 (2021), [arXiv:2006.01580].

\bibitem{Barrow:2020kug} J. D. Barrow, S. Basilakos, and E. N. Saridakis, \textit{Big Bang Nucleosynthesis constraints on Barrow entropy}, Phys. Lett. B {\bf 815}, 136134 (2021), [arXiv:2010.00986].

\bibitem{Leon:2021wyx} G. Leon, J. Maga\~na, A. Hern\'andez-Almada, M. A. Garc\'\i{}a-Aspeitia, T. Verdugo, and V. Motta, \textit{Barrow Entropy Cosmology: an observational approach with a hint of stability analysis}, JCAP {\bf 12}, 032 (2021), [arXiv:2108.10998].

\bibitem{Lymperis:2021qty} A. Lymperis, S. Basilakos, and E. N. Saridakis, \textit{Modified cosmology through Kaniadakis horizon entropy}, Eur. Phys. J. C {\bf 81}, 1037 (2021), [arXiv:2108.12366].

\bibitem{Ghoshal:2021ief} A. Ghoshal and G. Lambiase, \textit{Constraints on Tsallis Cosmology from Big Bang Nucleosynthesis and Dark Matter Freeze-out}, (2021), [arXiv:2104.11296].

\bibitem{Jizba:2022bfz} P. Jizba and G. Lambiase, \textit{Tsallis cosmology and its applications in dark matter physics with focus on IceCube high-energy neutrino data}, Eur. Phys. J. C {\bf 82}, 1123 (2022), [arXiv:2206.12910].

\bibitem{Keskin:2021zct} A. I. Keskin, \textit{The inflationary era of the universe via Tsallis cosmology}, Int. J. Geom. Meth. Mod. Phys. {\bf 19}, 2250005 (2022).

\bibitem{Luciano:2022ely} G. G. Luciano and J. Gine, \textit{Baryogenesis in non-extensive Tsallis Cosmology}, Phys. Lett. B {\bf 833}, 137352 (2022), [arXiv:2204.02723].

\bibitem{Dheepika:2022sio} M. Dheepika, H. B. V. T., and T. K. Mathew, \textit{Emergence of cosmic space in Tsallis modified gravity from equilibrium and non-equilibrium thermodynamic perspective}, Phys. Scripta {\bf 99}, 015014 (2024), [arXiv:2211.14039].

\bibitem{Luciano:2022knb} G. G. Luciano, \textit{Modified Friedmann equations from Kaniadakis entropy and cosmological implications on baryogenesis and ${}^7 Li$-abundance}, Eur. Phys. J. C {\bf 82}, 314 (2022).

\bibitem{Nojiri:2022nmu} S. Nojiri, S. D. Odintsov, and T. Paul, \textit{Modified cosmology from the thermodynamics of apparent horizon}, Phys. Lett. B {\bf 835}, 137553 (2022), [arXiv:2211.02822].

\bibitem{Luciano:2022pzg} G. G. Luciano and E. N. Saridakis, \textit{Baryon asymmetry from Barrow entropy: theoretical predictions and observational constraints}, Eur. Phys. J. C {\bf 82}, 558 (2022), [arXiv:2203.12010].

\bibitem{Basilakos:2023kvk} S. Basilakos, A. Lymperis, M. Petronikolou, and E. N. Saridakis, \textit{Alleviating both $H_0$ and $\sigma _8$ tensions in Tsallis cosmology}, Eur. Phys. J. C {\bf 84}, 297 (2024), [arXiv:2308.01200].

\bibitem{Lambiase:2023ryq} G. Lambiase, G. G. Luciano, and A. Sheykhi, \textit{Slow-roll inflation and growth of perturbations in Kaniadakis modification of Friedmann cosmology}, Eur. Phys. J. C {\bf 83}, 936 (2023), [arXiv:2307.04027].

\bibitem{Mohammadi:2023lss} H. Mohammadi and A. Salehi, \textit{Friedmann equations with the generalized logarithmic modification of Barrow entropy and Tsallis entropy}, Phys. Lett. B {\bf 839}, 137794 (2023).

\bibitem{Salehi:2023gzv} A. Salehi, \textit{Test of Barrow entropy using a model independent approach}, Eur. Phys. J. C {\bf 83}, 1027 (2023), [arXiv:2309.15279].

\bibitem{Jizba:2023fkp} P. Jizba and G. Lambiase, \textit{Constraints on Tsallis Cosmology from Big Bang Nucleosynthesis and the Relic Abundance of Cold Dark Matter Particles}, Entropy {\bf 25}, 1495 (2023), [arXiv:2310.19045].

\bibitem{Luciano:2023roh} G. G. Luciano, \textit{Constraining barrow entropy-based cosmology with power-law inflation}, Eur. Phys. J. C {\bf 83}, 329 (2023), [arXiv:2301.12509].

\bibitem{Jizba:2024klq} P. Jizba, G. Lambiase, G. G. Luciano, and L. Mastrototaro, \textit{Imprints of Barrow\textendash{}Tsallis cosmology in primordial gravitational waves}, Eur. Phys. J. C {\bf 84}, 1076 (2024), [arXiv:2403.09797].

\bibitem{Petronikolou:2024zcj} M. Petronikolou, S. Basilakos, A. Lymperis, and E. Saridakis, \textit{Alleviating both $H_0$ and $\sigma_8$ tensions through Tsallis entropy}, PoS {\bf CORFU2023}, 174 (2024).

\bibitem{Mondal:2024wno} S. Mondal and A. Choudhuri, \textit{Dynamics of cosmological phase crossover during Bose\textendash{}Einstein condensation of dark matter in Tsallis cosmology}, Eur. Phys. J. C {\bf 84}, 1174 (2024).

\bibitem{Asghari:2024sbu} M. Asghari, A. Allahyari, and D. F. Mota, \textit{Gravitational wave probes of Barrow cosmology with LISA standard sirens}, JCAP {\bf 06}, 044 (2024), [arXiv:2404.13025].

\bibitem{Karabat:2024trf} M. F. Karabat, \textit{Barrow entropic cosmology with exponential potential field}, Mod. Phys. Lett. A {\bf 39}, 2450109 (2024).
\bibitem{Wu2026}C. H. Wu and Y. C. Ong,  \textit{Cosmology with Logarithmic Corrected Horizon Entropy According to the Generalized Entropy and Variable-$G$ Correspondence}, JHEP {\bf 08}, 145 (2026), [arXiv:2603.23551].
\bibitem{Moradpour2019} H. Moradpour, C. Corda, A. H. Ziaie, and S. Ghaffari, \textit{The extended uncertainty principle inspires the
        R\'enyi entropy},  EPL {\bf 127}, 60006 (2019), [arXiv:1902.01703].

    \bibitem{Jizba2022} P. Jizba, G. Lambiase, G. G. Luciano, and L. Petruzziello,
    \textit{Decoherence limit of quantum systems obeying
        generalized uncertainty principle: New paradigm for
        Tsallis thermostatistics}, Phys. Rev. D {\bf 105}, L121501 (2022), [arXiv:2201.07919].

    \bibitem{Jizba2023} P. Jizba, G. Lambiase, G. G. Luciano, and L. Petruzziello,
    \textit{Coherent states for generalized uncertainty relations
        as Tsallis probability amplitudes: New route to
        nonextensive thermostatistics},
    Phys. Rev. D {\bf 108}, 064024 (2023), [arXiv:2308.12368].

\bibitem{Lucianobis}G.~G.~Luciano and E.~N.~Saridakis, \textit{Holographic dark energy
from a new two-parameter entropic functional}, Phys. Lett. B
\textbf{879}, 140674 (2026) [arXiv:2603.10964].

\bibitem{Keskin:2023kk} A. I. Keskin and K. Kurt, \textit{Constant-roll inflation field
with Tsallis entropic proposal}, Eur. Phys. J. C \textbf{83}, 72
(2023).

\bibitem{tHooft:1993dmi} G. 't Hooft, \textit{Dimensional reduction in quantum gravity}, [arXiv:gr-qc/9310026].

\bibitem{Susskind:1994vu} L. Susskind, \textit{The World as a hologram}, J. Math. Phys. {\bf 36}, 6377 (1995), [arXiv:hep-th/9409089].

\bibitem{Tsallis:2013} C. Tsallis and L. J. L. Cirto, \textit{Black hole thermodynamical entropy}, Eur. Phys. J. C {\bf 73}, 2487 (2013), [arXiv:1202.2154].

\bibitem{Tsallis:2019giw} C. Tsallis, \textit{Black Hole Entropy: A Closer Look}, Entropy {\bf 22}, 17 (2019).

\bibitem{Barrow:2020tzx} J. D. Barrow, \textit{The Area of a
Rough Black Hole}, Phys. Lett. B {\bf 808}, 135643 (2020), [arXiv:2004.09444].

\bibitem{Jalalzadeh:2021gtq} S. Jalalzadeh, F. R. da Silva,
 and P. V. Moniz, \textit{Prospecting black hole thermodynamics with fractional quantum mechanics}, Eur. Phys. J. C {\bf 81}, 632 (2021), [arXiv:2107.04789].

\bibitem{Jalalzadeh:2022uhl} S. Jalalzadeh, E. W. O. Costa
and P. V. Moniz, \textit{de Sitter fractional quantum cosmology}, Phys. Rev. D {\bf 105}, L121901 (2022), [arXiv:2206.07818].

\bibitem{Buoninfante:2020guu} L. Buoninfante, G. G. Luciano, L. Petruzziello, and F. Scardigli, \textit{Bekenstein bound and uncertainty relations}, Phys. Lett. B {\bf 824}, 136818 (2022), [arXiv:2009.12530].

\bibitem{Dagotto:1989gp} E. Dagotto, A. Kocic, and J. B. Kogut, \textit{Collapse of the
wave function, anomalous dimensions and continuum limits in model
scalar field theories}, Phys. Lett. B {\bf 237}, 268 (1990).

\bibitem{Ilkhchi2026} N. S. Ilkhchi, A. Rezaei Akbarieh, and Y. Heydarzade,
    \textit{Thermodynamics of FLRW universe in quadratic gravity},
    Int. J. Geom. Methods Mod. Phys. 2650348 (2026), [arXiv:2507.12055].

\bibitem{Hay1} S.~A.~Hayward, \textit{Unified first law of black-hole dynamics and relativistic thermodynamics},
Class.\ Quant.\ Grav.\ {\bf 15}, 3147 (1998)
[arXiv:gr-qc/9710089].
\bibitem{Hay2} S.~A.~Hayward, S.~Mukohyama and M.~C.~Ashworth, \textit{Dynamic black-hole entropy}, Phys.\ Lett.\ A {\bf 256}, 347 (1999) [arXiv:gr-qc/9810006].
\bibitem{Bak} D. Bak and S. J. Rey, \textit{Cosmic Holography,} Class. Quant. Grav. {\bf17}, L83 (2000), [arXiv:hep-th/9902173].

\bibitem{Planck:2018vyg} N. Aghanim and et al., \textit{Planck 2018 results. VI. Cosmological parameters}, Astron. Astrophys. {\bf 641}, A6 (2020), [arXiv:1807.06209].
\bibitem{Lu2025}H. L\"u, S. Di Gennaro, and Y. C. Ong,
    \textit{Generalized entropy implies varying-$G$: Horizon area dependent field equations and black hole-cosmology coupling},
    Ann. Phys. {\bf 474}, 169914 (2025), [arXiv:2407.00484].
\bibitem{Ong2026}Y. C. Ong, \textit{How Much Geometry Does Horizon Entropy
        Determine? A Discourse on Entropy, Gravity, and  Observable Quantities}, (2026), [arXiv:2609.01720].
\bibitem{Sheykhi2025MOND}A. Sheykhi and L. Liravi, \textit{MOND theory and thermodynamics
of spacetime}, Phys. Dark Univ. {\bf 49}, 101967 (2025),
[arXiv:2510.14345].
\bibitem{Sheykhi2025Nonsingular}A. Sheykhi, L. Liravi, and K. Jusufi, \textit{Thermodynamical
properties of nonsingular universe}, Phys. Dark Univ. {\bf 48},
101931 (2025), [arXiv:2407.21426].
\bibitem{Sheykhi2025BBN}A. Sheykhi, A. Shahbazi Sooraki, and L. Liravi, \textit{Big bang
nucleosynthesis constraints on dual Kaniadakis cosmology}, Phys.
Rev. D {\bf 112}, 103546 (2025), [arXiv:2504.21146].
\bibitem{wang2} B. Wang, Y. Gong, E. Abdalla, \textit{Thermodynamics of an accelerated expanding universe},
Phys. Rev. D {\bf74}, 083520 (2006), [arXiv:gr-qc/0511051].

\bibitem{wang3} J. Zhou, B. Wang, Y. Gong, E. Abdalla, \textit{The generalized second law of thermodynamics in the accelerating universe},
Phys. Lett. B {\bf652}, 86 (2007), [arXiv:0705.1264].

\bibitem{SheyGSL} A. Sheykhi, B. Wang, \textit{Generalized second law of thermodynamics in
    GB braneworld,} Phys. Lett. B {\bf678}, 434 (2009),
[arXiv:0811.4478].
\bibitem{Pavon2} G. Izquierdo and D. Pavon, \textit{Dark energy and the generalized second law},
Phys. Lett. B {\bf633}, 420 (2006), [arXiv:astro-ph/0505601].
\bibitem{OdSR}S.~D.~Odintsov and V.~K.~Oikonomou,
\textit{Inflationary Dynamics with a Smooth Slow-Roll to
Constant-Roll Era Transition,} JCAP \textbf{04}, 041 (2017),
[arXiv:1703.02853].

\bibitem{Inf1}
S.~Nojiri, S.~D.~Odintsov and V.~K.~Oikonomou, \textit{Modified
Gravity Theories on a Nutshell: Inflation, Bounce and Late-time
Evolution,} Phys. Rept. \textbf{692}, 1 (2017),
[arXiv:1705.11098].

\bibitem{Inf2}
J.~c.~Hwang and H.~Noh, \textit{Classical evolution and quantum
generation in generalized gravity theories including string
corrections and tachyon: Unified analyses,} Phys. Rev. D
\textbf{71}, 063536 (2005), [arXiv:gr-qc/0412126].

\bibitem{duality} M.~Alhallak, N.~Chamoun and M.~S.~Eldaher,
\textit{Salvaging power-law inflation through warming,} Eur. Phys.
J. C \textbf{83}, 533 (2023), [arXiv:2212.04935].

\bibitem{Carrol} G.~N.~Remmen and S.~M.~Carroll, {\it{How Many $e$-Folds Should We
Expect from High-Scale Inflation?}}, Phys. Rev. D \textbf{90},
063517 (2014).

\bibitem{Piattella2018} O. F. Piattella, \textit{Lecture Notes in Cosmology}, Springer,
Cham (2018), [arXiv:1803.00070].

\bibitem{Kaur2024}M. Kaur, D. Nandi, and S. Raghavan B.,
    \textit{Unifying inflationary and reheating solution},
    JCAP {\bf 05}, 045 (2024), [arXiv:2309.10570].

\bibitem{Nandi2026}D. Nandi, S. Yadav, and M. Kaur,
    \textit{Precision Inflationary Predictions:
        Impact of Accurate End-of-Inflation Dynamics},
    Phys. Dark Univ. {\bf 52}, 102325 (2026),
    [arXiv:2407.01713].


\bibitem{ConPlanck}
M.~Tristram, \textit{et al.} \textit{Improved limits on the
tensor-to-scalar ratio using BICEP and Planck data}, Phys. Rev. D
\textbf{105}, 083524 (2022), [arXiv:2112.07961].

\end{thebibliography}
\end{document}